%% file: ms.tex
\documentclass[aps,prx,twocolumn,superscriptaddress,nofootinbib,floatfix,10pt]{revtex4-2}
\usepackage{newtxtext,newtxmath}
\usepackage{graphicx}
\usepackage{url}
\usepackage[hidelinks]{hyperref}
\usepackage{orcidlink}
\newcommand{\placefig}[1]{#1}
\renewcommand{\thetable}{\arabic{table}}  
\renewenvironment{figure}[1][tp]{\begin{figure*}[#1]}{\end{figure*}}
\renewenvironment{table}[1][tp]{\begin{table*}[#1]}{\end{table*}}

\begin{document}
\def\scititle{Molecules as Coulomb problems: all-particle neural quantum Monte Carlo}
\title{\scititle}
\author{Corey Adams}
\email[Corresponding author: ]{coreya@nvidia.com}
\affiliation{NVIDIA Corporation, Santa Clara, CA, USA}
\author{Alessandro Lovato\,\orcidlink{0000-0002-2194-4954}}
\affiliation{INFN-TIFPA Trento Institute of Fundamental Physics and Applications, Trento, Italy}
\affiliation{Physics Division, Argonne National Laboratory, Argonne, Illinois, USA}
\affiliation{Computational Science (CPS) Division, Argonne National Laboratory, Argonne, Illinois, USA}
\affiliation{Instituto de F\'{\i}sica Corpuscular (IFIC), Consejo Superior de Investigaciones Cient\'{\i}ficas (CSIC) and Universidad de Valencia, E-46980 Paterna, Valencia, Spain}
\author{Kin Long Kelvin Lee}
\affiliation{NVIDIA Corporation, Santa Clara, CA, USA}
\input{sections/figures}

\begingroup \let\bfseries\relax \let\boldmath\relax
\input{sections/abstract}

\endgroup
\maketitle

\input{sections/introduction}

\input{sections/ansatz}

\input{sections/tables}  
\input{sections/results}

\bibliography{refs}
\bibliographystyle{apsrev4-2}
\input{sections/backmatter}

\clearpage
\onecolumngrid
\input{sections/supplement_front}

\input{sections/methods}

\input{sections/supplementary_text}

\input{sections/supplementary_figures}

\input{sections/supplementary_tables}

\end{document}

%% file: sections/figures.tex
\newcommand{\FigAnsatz}{%
\begin{figure}[tp]
	\centering
	\includegraphics[width=\textwidth]{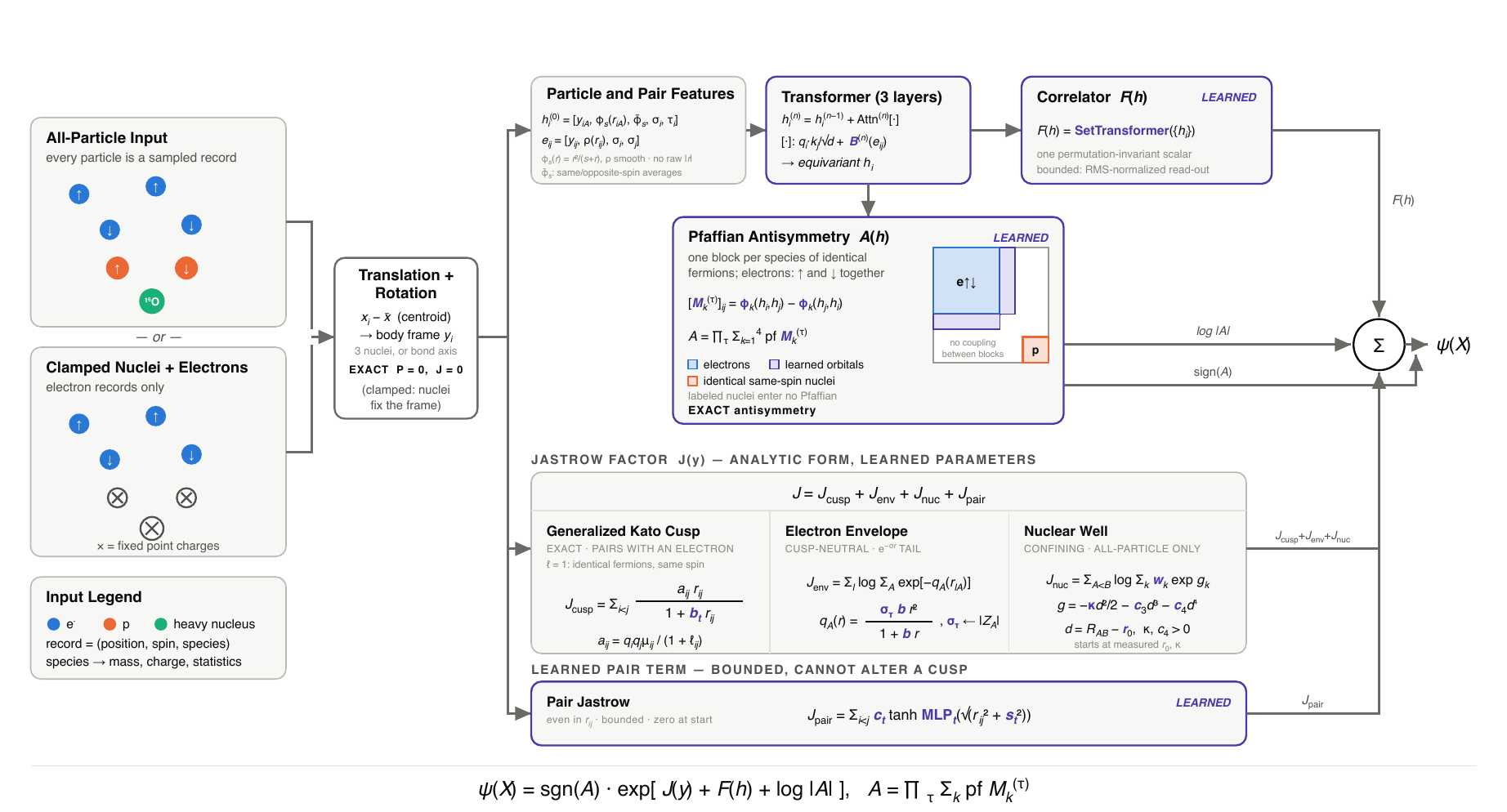}
	\caption{\textbf{The all-particle ansatz.} Every particle (electron, proton or heavier nucleus) enters as a record
	of position, spin and species. Coordinates are measured from the centroid and expressed in a frame that rotates
	with the molecule, which makes the state exactly translation-invariant with $J=0$. A transformer produces one
	feature vector per particle; these feed a permutation-invariant correlator $F$ and Pfaffian blocks, one per
	species of identical fermions, which carry the sign. The Jastrow factor $J$ supplies the cusps, the electron
	envelope and the nuclear well in closed form, plus a bounded learned pair term; together $\psi = e^{J+F}A$
	(Eq.~\ref{eq:psi}). Purple: learned networks and parameters. The clamped-nucleus calculation uses the same
	network with the nuclei replaced by fixed point charges.}
	\label{fig:ansatz}
\end{figure}}

\newcommand{\FigFamilies}{%
\begin{figure}[tp]
	\centering
	\includegraphics{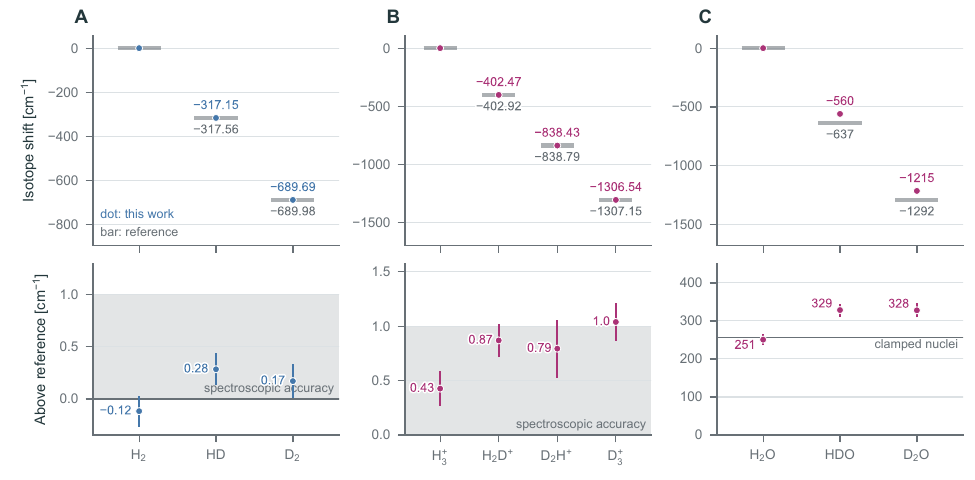}
	\caption{\textbf{Isotopologue families from nuclear masses alone.} (\textbf{A}) H$_2$, HD and D$_2$; (\textbf{B}) H$_3^+$, H$_2$D$^+$, D$_2$H$^+$ and D$_3^+$; (\textbf{C}) H$_2$O, HDO and D$_2$O. Upper panels: isotope shift relative to the all-hydrogen member, in cm$^{-1}$ (colored dots, this work; gray bars, reference; both values printed). Because the clamped-nucleus energy is identical across an isotopologue family, the shift comes entirely from nuclear motion. Lower panels: energy of each isotopologue above its reference, in cm$^{-1}$ (1~cm$^{-1}$ = 4.556~$\mu$Ha), with 1$\sigma$ statistical uncertainties from frozen evaluations (the final weights evaluated with the optimizer switched off). Gray band: spectroscopic accuracy, 1~cm$^{-1}$. References: (A) exact nonrelativistic energies~\cite{pachucki2016h2,pachucki2018hd,pachucki2019d2}. (B) Clamped-nucleus energy~\cite{pavanello2009} plus zero-point energy and diagonal Born--Oppenheimer correction, with the H$_3^+$ $(1,1)$ level from~\cite{muolo2018}; H$_3^+$ is shown in its labeled-proton $(0,0)$ level, all four ions are trained identically for 10,000 steps, and every isotope shift agrees with the reference to better than 0.1\%. (C) Reference shifts from zero-point~\cite{hewitt2005} and diagonal-correction differences (uncertainties of 2~cm$^{-1}$ for HDO and 4~cm$^{-1}$ for D$_2$O, not plotted); the horizontal gray line marks the clamped-nucleus H$_2$O error of the same network against its reference~\cite{caffarel2016} (1$\sigma$ statistical uncertainty 27~cm$^{-1}$). Both H$_2$O references use that same clamped-nucleus value, so its uncertainty cancels when comparing the all-particle and clamped-nucleus errors.}
	\label{fig:families}
\end{figure}}

\newcommand{\FigHthree}{%
\begin{figure}[tp]
	\centering
	\includegraphics{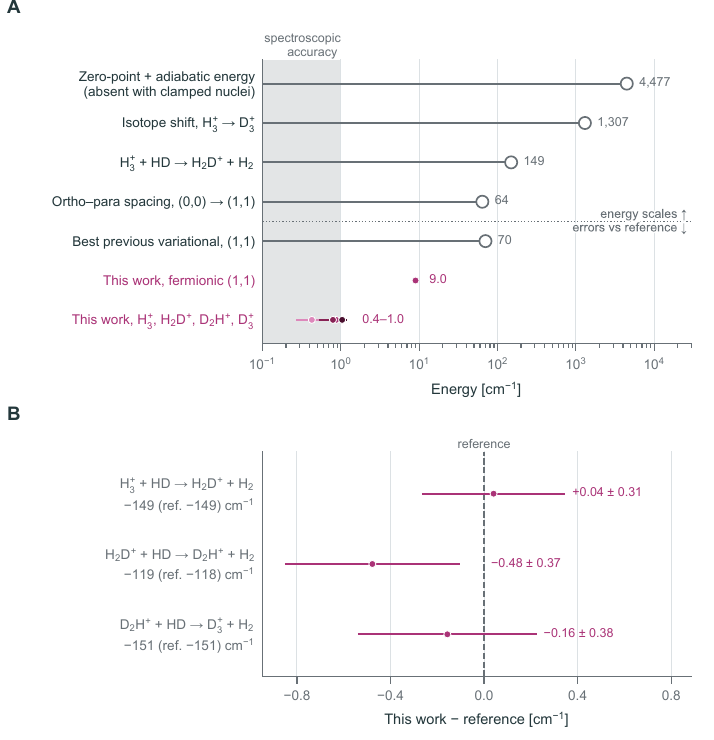}
	\caption{\textbf{H$_3^+$ and its deuteration.} (\textbf{A}) The problem on one scale, logarithmic axis, cm$^{-1}$. Above the dotted line: energies a calculation must resolve to describe H$_3^+$ chemistry: the zero-point and diagonal Born--Oppenheimer energy, which a clamped-nucleus calculation omits (the labeled $(0,0)$ reference of Table~\ref{tab:energies} minus the clamped-nucleus minimum~\cite{pavanello2009}); the isotope shift to D$_3^+$; the first deuteration reaction energy; and the ortho--para spacing~\cite{lindsay2001}. Below: errors against the reference for the best previous variational energy of the allowed $(1,1)$ level~\cite{muolo2018}, our fermionic $J=1$ calculation of that level, and our four labeled isotopologues (Fig.~\ref{fig:families}B), shaded light to dark from H$_3^+$ to D$_3^+$. Gray band: spectroscopic accuracy, 1~cm$^{-1}$. (\textbf{B}) Deuteration by HD. Each row gives the reaction energy $\Delta E_0$ from this work and from reference energies (cm$^{-1}$); the plot shows their difference with its 1$\sigma$ statistical uncertainty, and the dashed line marks agreement. H$_3^+$ is placed in its Pauli-allowed $(1,1)$ level by adding the measured $(0,0)\rightarrow(1,1)$ spacing~\cite{lindsay2001}. All four ions are trained identically, so their common error cancels.}
	\label{fig:h3plus}
\end{figure}}

\newcommand{\FigDzero}{%
\begin{figure}[tp]
	\centering
	\includegraphics{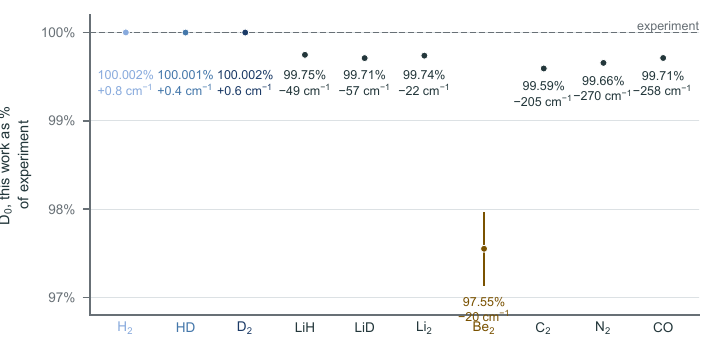}
	\caption{\textbf{Dissociation energies of diatomic molecules against experiment.} $D_0$, the energy required to separate the molecule from its ground vibrational state into atoms, computed directly as the energy of the separated atoms minus the all-particle energy of the molecule, with no zero-point or finite-mass correction added. Each point is labeled with $D_0$ as a percentage of experiment and the difference in cm$^{-1}$; 1$\sigma$ statistical uncertainties are smaller than the dots except for Be$_2$. H$_2$, HD, D$_2$, LiH, LiD, Li$_2$ and Be$_2$ use exact finite-mass atoms, so their $D_0$ values are strict lower bounds to the nonrelativistic dissociation energies; C$_2$, N$_2$ and CO use nonrelativistic atomic estimates and experimental values corrected to spin--orbit-averaged atoms. Because our calculations are nonrelativistic while experiment includes relativistic and QED effects ($-0.73$~cm$^{-1}$ in $D_0$ for the hydrogen series), H$_2$, HD and D$_2$ sit 0.8, 0.4 and 0.6~cm$^{-1}$ above experiment while agreeing with the exact nonrelativistic $D_0$~\cite{pachucki2018h2,pachucki2018hd,pachucki2019d2} to 0.1, 0.3 and 0.2~cm$^{-1}$. Values and sources are listed in Table~\ref{tab:diatomics}.}
	\label{fig:d0}
\end{figure}}

%% file: sections/abstract.tex
\begin{abstract} \bfseries \boldmath
Nonrelativistic molecular theory has rested for nearly a century upon the Born--Oppenheimer approximation, with
non-physical fixed-location nuclei used to make many systems tractable. In this work, we show that neural-network
wavefunctions are expressive enough to solve the full Coulomb problem of electrons and nuclei, and apply them to
molecules of up to 27 particles, well beyond the few-particle systems that benchmark-quality all-particle
calculations have reached. Physical symmetries are encoded natively, enabling compact networks with no
pretraining required, reaching spectroscopic accuracy on the hydrogen isotopologues. Further, we show how the
exactly rotationally invariant ground states can be used to construct ortho--para splittings that agree with
experimental measurements: within 0.3\% for H$_2$ and N$_2$, and within 2.1\% for H$_2$O.
\end{abstract}

%% file: sections/introduction.tex
\noindent
Nearly a century of molecular theory rests on a single approximation. Born and Oppenheimer's 1927 factorization \cite{born1927} separates the light electrons from the heavy nuclei: electrons are solved in the field of \emph{clamped nuclear point charges}, and the nuclei move afterward on the resulting potential-energy surface. Molecular geometry, bond length and vibrational modes all come from this picture, and the bargain has been extraordinarily productive. Yet it has costs. Nuclear masses do not appear in the clamped-nucleus Hamiltonian at all, so isotope chemistry is invisible to it: H$_2$, HD and D$_2$ are the \emph{same} electronic-structure calculation. Zero-point motion and vibrational averaging must be reassembled afterward. Some observables exist only beyond the approximation: HD carries a permanent electric dipole moment ($\sim 8 \times 10^{-4}$ D \cite{nelson1982,pachucki2008hd}) because the finite nuclear masses break the inversion symmetry that clamped nuclei would enforce. The exact nonrelativistic molecule, by contrast, is simple to state: $N$ point charges interacting through Coulomb's law. This Coulomb problem has no geometry and no potential-energy surface, and it makes no distinction of principle between an electron and a nucleus.

Solving molecules as Coulomb problems is a mature and very precise tradition, but one confined to few particles. Variational calculations in explicitly correlated Gaussian bases, with the permutational symmetry of identical nuclei imposed by explicit projection, have carried few-particle systems to spectroscopic accuracy and beyond \cite{bubin2013,mitroy2013,matyus2019}. The all-particle ground state of H$_2$ is known to about twelve digits ($-$1.164 025 030 883 1 Ha) \cite{pachucki2018h2,puchalski2019h2}, and with relativistic and QED corrections its dissociation energy matches experiment to better than $10^{-4}$ cm$^{-1}$ \cite{pachucki2026jctc,holsch2019,puchalski2019h2}. These methods pay for their precision with basis constructions and symmetry projections whose cost grows with the factorials of the numbers of identical particles. The practical frontier has stood for years at seven or eight particles, for diatomics such as BH \cite{bubin2009bh,nasiri2025bh}, where a 2025 calculation with 5,000 basis functions is described by its authors as the practical limit. No all-particle variational calculation of benchmark quality exists for any polyatomic molecule. Even for five-particle H$_3^+$, first treated with all particles two decades ago~\cite{cafiero2004}, the best variational energy for the lowest level allowed by the Pauli principle remains a few tenths of a millihartree above the reference estimate for that level \cite{muolo2018,muolo2019}, and thirteen-particle water has been reached only at an accuracy of about 10~mHa \cite{tubman2014}.

Two lines of work have approached the full problem from the clamped-nucleus side. The first quantizes part or all of the nuclear motion on top of electronic-structure ideas. Nuclear-electronic orbital and multicomponent methods treat selected protons quantum mechanically in the field of the remaining clamped nuclei \cite{pavosevic2020,hammesschiffer2021}, and an orbital-based treatment of all particles has reached twelve-particle BH$_3$, where no reference energy exists to test it~\cite{muolo2020}. Path-integral molecular dynamics moves quantum nuclei on a precomputed, machine-learned or on-the-fly potential-energy surface, and has made nuclear quantum effects in water and the hydrated proton a quantitative subject \cite{markland2018,marx1999,ceriotti2016}. Quantum Monte Carlo has gone further for individual molecules: all four particles of H$_2$ by an exact Green's-function calculation \cite{traynor1991}, LiH and H$_2$O by fixed-node diffusion Monte Carlo of electrons and nuclei \cite{tubman2014} (later extended to the first-row hydrides \cite{yang2015}), H$_3^+$ at finite temperature by path-integral Monte Carlo \cite{kylanpaa2011}, and dense hydrogen by coupled electron--ion Monte Carlo \cite{pierleoni2006}. None of these became a general, systematically improvable ground-state method.

The second line is the neural-network wavefunction. After compact neural states were shown to capture strongly correlated spin systems \cite{carleo2017}, FermiNet, PauliNet and Psiformer brought clamped-nucleus electronic structure to chemical accuracy with a single trainable function in place of curated basis expansions \cite{pfau2020,hermann2020,vonglehn2023}, and the approach now covers excited states \cite{pfau2024}, positronic complexes \cite{cassella2024} and periodic systems \cite{cassella2023,pescia2024}. In nuclear physics, neural quantum states have from the start treated \emph{every} particle as a sampled quantum particle with spin and isospin labels \cite{adams2021}, so nothing in neural variational Monte Carlo requires clamped coordinates. Neural ans\"atze have recently begun to cross the Born--Oppenheimer line for molecules as well. PermNet \cite{cai2026permnet} solved H$_2$ isotopologues, NH$_3$ and muoniated ethylene with sums of products of electronic and nuclear factors, in the spirit of the Born--Huang expansion. All-particle H$_2$ has also been computed with neural wavefunctions \cite{zhang2025schrodingernet,cassella2024thesis}. Neural wavefunctions also treat quantum muons and protons in organic radicals~\cite{carr2026}, and protons and electrons together in dense and solid hydrogen \cite{linteau2026,chai2025}.

These molecular ans\"atze either factorize the wavefunction into electronic and nuclear parts or leave the coalescence conditions to be learned, and those that impose cusps use the clamped-nucleus form. None has reached the exactly known all-particle energies of the few-body benchmarks to spectroscopic accuracy with a variational bound. For H$_2$, the closest neural result lies 6~cm$^{-1}$ below exact, from a non-variational loss~\cite{zhang2025schrodingernet}. What has been missing is a single unfactorized wavefunction that builds in the analytic structure of the Coulomb problem (coalescence conditions, with the correct reduced mass, for \emph{every} pair type, exchange symmetry for \emph{every} species of identical particles, and exact center-of-mass separation), validated against the few-body benchmarks and then carried past them.

Here we treat the molecule as the Coulomb problem it is. One compact neural wavefunction (Fig.~\ref{fig:ansatz}) is defined over particle \emph{records} (position, spin and species), so the same code describes clamped-nucleus electronic structure and fully quantum molecules. The analytic structure is exact by construction. A generalized Kato condition fixes the coalescence behavior of every particle pair, Pfaffians impose Fermi statistics on each species of identical fermions~\cite{kim2024fermigas,gao2024pfaffians}, and translation invariance removes the center-of-mass kinetic energy. The networks have $1.3$--$4.2\times10^5$ parameters, comparable to the smallest clamped-nucleus neural networks~\cite{gao2026nucleonet} and below FermiNet and Psiformer ($0.7$--$6.5\times10^6$ for the same molecules~\cite{vonglehn2023}), and are trained from random initialization by variational Monte Carlo with no pretraining and no clipping. The optimizer is SPRING~\cite{goldshlager2024}, a stochastic-reconfiguration (natural-gradient) method with momentum whose linear system is solved in the space of the sampled walkers~\cite{chen2024minsr}; we do not use Kronecker-factored approximate curvature. Most systems are also computed with clamped nuclei by the same code, so the energy of nuclear motion can be read off as a difference.
\placefig{\FigAnsatz}

We validate the method on H$_2$, HD and D$_2$, whose energies are known exactly, and then compute what a clamped-nucleus calculation cannot. Because the ground state is exactly rotation-invariant, one wavefunction yields the rotational levels and nuclear-spin isomers of the molecule with its electronic error cancelled. Nuclear statistics become a choice of symmetry, which gives the Pauli-allowed ground level of H$_3^+$ directly. Isotope chemistry follows from the masses alone, from the deuteration of H$_3^+$ to the isotopologues of thirteen-particle water (Fig.~\ref{fig:families}). Finally, electron correlation and nuclear motion are treated together in the correlation-bound beryllium dimer \cite{merritt2009} and in C$_2$, and the method runs stably for the 27-particle Zundel cation \cite{vendrell2007}.
\placefig{\FigFamilies}

%% file: sections/ansatz.tex
\subsection*{An ansatz for the whole Coulomb problem}

A molecule is a set of charged particles: electrons, protons, deuterons and heavier nuclei. Without external fields and relativistic effects, its Hamiltonian in atomic units is
\[
\hat H \;=\; -\sum_{i=1}^{N}\frac{\nabla_i^2}{2m_i} \;+\; \sum_{i<j}\frac{q_iq_j}{|\mathbf r_i-\mathbf r_j|}.
\]
\noindent Masses, charges and the statistics of identical particles specify the molecule completely. We solve this Hamiltonian directly, with every particle treated as a quantum particle, and call this the \textbf{all-particle} treatment. The same code with the nuclei replaced by fixed point charges gives the conventional \textbf{clamped-nucleus} treatment. The difference of the two energies is the energy of nuclear motion, up to the difference of the two variational errors.

Three properties of the exact eigenstates can be imposed on a trial wavefunction without approximation.
It is unchanged when the whole molecule is translated or rotated.
It is antisymmetric under exchange of identical fermions, nuclei as well as electrons.
And its slope is fixed wherever an electron meets another particle (the Kato cusp condition~\cite{kato1957}).
Earlier neural wavefunctions impose some of these properties exactly for electrons with clamped nuclei~\cite{hermann2020} and learn the rest; we impose all three for every particle by construction (for nucleus--nucleus pairs, see Methods), for any network weights, and guarantee normalizability as well (Table~\ref{tab:exact}).
The network is left with the one job that has no closed form, correlation.
Each exact property removes a direction that the optimizer would otherwise have to discover, and in which it could fail. In particular, the local energy stays finite wherever an electron meets another particle. The nucleus--nucleus cusp is only approximate, but two nuclei never come close enough for it to matter (Methods). The local energy therefore diverges only on the nodal surface, and no quantity is clipped during training or evaluation. That divergence needs no special handling: near a node the local energy grows as the inverse of the distance to it while $|\psi|^2$ vanishes as the square of that distance, so both the mean and the variance of the sampled local energy are finite. No run in this work was clipped; the only training instabilities we met came from the nuclear well of LiH and LiD, not from the local energy, and were removed by a bound on one of its parameters (Supplementary Text).

Three symmetries are not in this list: parity, total spin and time reversal. Parity is not included by construction here, but is exact for diatomics, whose inputs are unchanged by inversion. For larger molecules, inversion acts in the body frame as a reflection through the plane of the three anchor nuclei; the network is not constrained to be even under it, but the nondegenerate ground state is, and the optimization reaches it (the overlap of $\psi$ with its inverted image is 1.000 to within $10^{-4}$ for the water isotopologues; Supplementary Text). Of the total electron and nuclear spins, only the projections are fixed, by the spin labels. Time-reversal symmetry holds because $\psi$ is real.

\subsubsection*{The form of the wavefunction}

The network sees the molecule as a list of particle records. Each record is a position, a spin label and a species label (electron, proton, deuteron, oxygen-16, \ldots), and mass and charge come from the species. Removing the nuclei from the list and placing their charges at fixed points gives the clamped-nucleus molecule; changing one mass gives an isotopologue. Spin and species labels are fixed during sampling. This is exact, because the Hamiltonian contains neither spin nor any operation that turns one species into another.

The wavefunction (Fig.~\ref{fig:ansatz}) is the product of a Jastrow factor and a network:
\begin{equation}
\psi(X) = \underbrace{e^{J(\mathbf y)}}_{\text{Jastrow factor}}\times\underbrace{e^{F(h)}\,\prod_{\tau}\sum_{k=1}^{4}\operatorname{pf}M^{(\tau)}_k(h)}_{\text{network}},
\quad h=\mathcal B(\mathbf y).
\label{eq:psi}
\end{equation}
\noindent Here $\mathbf y$ are the particle coordinates in a frame that moves with the molecule, $\mathcal B$ is a transformer that produces one feature vector $h_i$ per particle, $F$ is a permutation-invariant correlator, and $M^{(\tau)}_k$ are antisymmetric pairing matrices, four for each species $\tau$ that has more than one member. The next three subsections take the frame, the network and the Jastrow factor $J$ in turn.

\subsubsection*{Translation and rotation}

We first subtract the centroid of all particles. The wavefunction is then exactly unchanged by translation, and its total momentum is zero. For molecules with three or more nuclei, we then express every coordinate in a body frame fixed to three chosen nuclei. For water these are the oxygen and the two hydrogens, and the axes are the bisector of the H--O--H angle, the in-plane direction perpendicular to it and their cross product. Every wavefunction in this work uses this bond-bisector frame. Its axes move with vibration (the asymmetric stretch tilts them, for example), which the network must absorb; an Eckart frame would avoid this and is left for future work. Rotating the whole molecule now changes nothing, so the wavefunction is exactly an eigenfunction of total angular momentum with $J=0$, as the ground state of an isolated molecule is. For diatomics the bond axis alone does not fix a frame. Instead, every displacement enters only through its component along the bond and its distance from the bond, and the state is exactly $\Sigma^+$, $J=0$.

\subsubsection*{Exchange}

Three transformer layers let every particle attend to every other, with species and spin as input channels, so permuting the input records permutes the output features in the same way (inputs and architecture in Materials and Methods~\cite{methods}). The correlator $F$ reduces the features to one number that is symmetric under every permutation. The sign of the wavefunction, and with it all of the exchange antisymmetry, comes from Pfaffians. For each species of identical fermions we build antisymmetric matrices whose entry $(i,j)$ is a learned function of $h_i$ and $h_j$, and sum their Pfaffians. A Pfaffian is the natural antisymmetric object for paired particles: a determinant of orbitals is a special case of it, and it pairs spin-up with spin-down particles directly~\cite{bajdich2008}.

Nuclei can be treated in two ways. Identical nuclei that share a species label are antisymmetrized by a Pfaffian of their own. Alternatively, each nucleus is given its own label, which makes the nuclei distinguishable; we call such nuclei \emph{labeled}. A labeled calculation converges to the lowest level of the full Hamiltonian whatever the nuclear-spin statistics, so labeling is exact whenever that level is allowed by the Pauli principle. That holds for every system computed here except H$_3^+$: H$_2$, HD and D$_2$; H$_2$D$^+$, D$_2$H$^+$ and D$_3^+$; para H$_2$O, HDO and D$_2$O; and the $J=0$, $\Sigma_g^+$ ground levels of Li$_2$, Be$_2$ and N$_2$. Labeling also lets one network describe a whole isotopologue family with only the masses changed. The labeled ground level of H$_3^+$ is forbidden by the Pauli principle, so we also compute H$_3^+$ with its three protons as identical fermions.

That H$_3^+$ calculation, ortho water and the $J=1$ level of H$_2$ need a state with one unit of angular momentum. Multiplying the rotation-invariant wavefunction by the direction cosine of a molecule-fixed axis with the laboratory $z$ axis gives an exact $J=1$, $M=0$ state (Eq.~\ref{eq:R2} below). When the two protons locked to the body frame are themselves identical fermions, as in ortho water and H$_3^+$, a two-branch version makes the state odd under their exchange at the same time while neglecting Coriolis coupling to the other two axes (Materials and Methods~\cite{methods}).

\subsubsection*{The Jastrow factor}

The Jastrow factor $J$ carries the analytic structure of the Coulomb problem. Its cusp term gives every pair of particles the slope $a_{ij}=q_iq_j\mu_{ij}$ at contact, where $\mu_{ij}$ is the reduced mass of the pair, halved for identical fermions of the same spin. This one rule covers electron--electron, electron--nucleus and nucleus--nucleus pairs. For every pair that includes an electron the cusp is exact. For two nuclei it holds only approximately, because the nuclear well and the body frame are not smooth where two nuclei coincide; no sampled configuration comes near such a point. An envelope binds each electron to the nuclei and an anharmonic well binds each pair of nuclei, which makes the wavefunction normalizable for any network weights. Every input to the network is smooth where an electron meets another particle, so the network cannot disturb those cusps. The proofs of these statements, the network inputs and the training procedure are given in Materials and Methods~\cite{methods}.

%% file: sections/tables.tex
\begin{table}
\centering
\small
\small
\renewcommand{\arraystretch}{0.8}
\caption{\textbf{Energies with clamped nuclei and with all particles quantum.}
$E$ is the frozen-evaluation energy; $\Delta = E - E_\text{ref}$, with the 1$\sigma$ statistical uncertainty of $E$. ``as all-H'': the clamped-nucleus energy does not depend on nuclear mass. $^\ddagger$All-particle run in the laboratory frame (an exact $J=0$ state of four equivalent protons requires the symmetry-projected construction of the Supplementary Text, not implemented), so not exactly rotation-invariant. $^\S$A reference built from the measured dissociation energy is 2.4~mHa higher, which would give $\Delta = +0.69$~mHa (Supplementary Text). Sources of all reference energies are given in the Supplementary Text; a dash marks systems without a reference value.}
\label{tab:energies}
\begin{tabular}{lrrrr}
\\
\hline
 & \multicolumn{2}{c}{Clamped nuclei} & \multicolumn{2}{c}{All particles} \\
\cline{2-3}\cline{4-5}
System & $E$ (Ha) & $\Delta$ (mHa) & $E$ (Ha) & $\Delta$ (mHa) \\
\hline
H$_2$ & $-$1.17447570 & $+0.00002 \pm 0.00095$ & $-$1.16402557 & $-0.00053 \pm 0.00068$ \\
H$_2$, $J=1$ (ortho) &  &  & $-$1.16348487 & $+0.00027 \pm 0.00074$ \\
HD & as all-H &  & $-$1.16547063 & $+0.00130 \pm 0.00069$ \\
D$_2$ & as all-H &  & $-$1.16716803 & $+0.00078 \pm 0.00073$ \\
LiH & $-$8.0705233 & $+0.0240 \pm 0.0043$ &  &  \\
Li$_2$ & $-$14.9948771 & $+0.0489 \pm 0.0078$ & $-$14.9928122 & $+0.0991 \pm 0.0062$ \\
Be &  &  & $-$14.6664313 & $+0.0037 \pm 0.0049$ \\
Be$_2$ & $-$29.338912 & $+0.077 \pm 0.017$ & $-$29.336462 & $+0.108 \pm 0.015$ \\
H$_3^+$, labeled protons & $-$1.3438339 & $+0.0017 \pm 0.0011$ & $-$1.32343623 & $+0.00194 \pm 0.00072$ \\
H$_3^+$, fermionic, $J=1$ &  &  & $-$1.3231051 & $+0.0409 \pm 0.0018$ \\
H$_2$D$^+$ &  &  & $-$1.32527004 & $+0.00396 \pm 0.00070$ \\
D$_2$H$^+$ &  &  & $-$1.3272564 & $+0.0036 \pm 0.0012$ \\
D$_3^+$ &  &  & $-$1.32938927 & $+0.00473 \pm 0.00079$ \\
CH$_4$$^\ddagger$ & $-$40.514409 & $+0.591 \pm 0.054$ & $-$40.465655 & -- \\
NH$_3$ & $-$56.563359 & $+1.041 \pm 0.078$ &  &  \\
H$_2$O & $-$76.437770 & $+1.17 \pm 0.12$ & $-$76.413829 & $+1.143 \pm 0.067$ \\
HDO & as all-H &  & $-$76.416379 & $+1.497 \pm 0.078$ \\
D$_2$O & as all-H &  & $-$76.419366 & $+1.494 \pm 0.086$ \\
C$_2$$^\S$ & $-$75.923421 & $+3.079 \pm 0.047$ & $-$75.915283 & -- \\
N$_2$ & $-$109.540886 & $+1.50 \pm 0.19$ & $-$109.531418 & -- \\
CO & $-$113.323531 & $+1.97 \pm 0.17$ & $-$113.315528 & -- \\
H$_2$CO & $-$114.505920 & -- & $-$114.472175 & -- \\
H$_5$O$_2^+$ & $-$153.197765 & -- & $-$153.130594 & -- \\
\hline
\end{tabular}
\end{table}

\begin{table}
\centering
\footnotesize
\setlength{\tabcolsep}{4pt}
\renewcommand{\arraystretch}{0.8}
\caption{\textbf{Rotational levels from the ground-state wavefunction.}
Energies of the $J=1$ levels above the $J=0$ ground state, from the $J=0$ wavefunction alone through Eq.~\ref{eq:R2}; no excited state is trained except for H$_2$. For H$_2$ the $J=1$ state was also trained directly (``trained''), and the gap is the difference of two frozen evaluations. For H$_3^+$ the parent is the labeled $(0,0)$ level, which the Pauli principle forbids; the $(1,1)$ value averages its two degenerate components. Uncertainties are statistical; the dominant systematic error is the vibrationally averaged geometry of $\psi$, notably the bend angle in the water isotopologues. Experimental levels are for the ground vibrational state (sources in the Supplementary Text).}
\label{tab:rotational}
\begin{tabular}{lllrrrrr}
\\
\hline
 & & & \multicolumn{2}{c}{This work} & \multicolumn{2}{c}{Experiment} & \\
\cline{4-5}\cline{6-7}
System & Level & Spin isomers & cm$^{-1}$ & mHa & cm$^{-1}$ & mHa & $\Delta$ (\%) \\
\hline
H$_2$ & $J=1$ & para $\rightarrow$ ortho & $118.48 \pm 0.22$ & $0.5398 \pm 0.0010$ & $118.487$ & $0.53987$ & $0.0$ \\
H$_2$ & $J=1$, trained & para $\rightarrow$ ortho & $118.67 \pm 0.20$ & $0.54070 \pm 0.00091$ & $118.487$ & $0.53987$ & $+0.2$ \\
HD & $J=1$ & -- & $89.24 \pm 0.15$ & $0.40661 \pm 0.00068$ & $89.228$ & $0.40655$ & $+0.0$ \\
D$_2$ & $J=1$ & ortho $\rightarrow$ para & $59.580 \pm 0.080$ & $0.27147 \pm 0.00036$ & $59.781$ & $0.27238$ & $-0.3$ \\
H$_3^+$ & $(1,1)$ & -- $\rightarrow$ para & $64.080 \pm 0.060$ & $0.29197 \pm 0.00027$ & $64.126$ & $0.29218$ & $-0.1$ \\
H$_3^+$ & $(1,0)$ & -- $\rightarrow$ ortho & $86.830 \pm 0.080$ & $0.39563 \pm 0.00036$ & $86.962$ & $0.39623$ & $-0.2$ \\
H$_2$D$^+$ & $1_{01}$ & para $\rightarrow$ para & $45.68 \pm 0.10$ & $0.20813 \pm 0.00046$ & $45.701$ & $0.20823$ & $0.0$ \\
H$_2$D$^+$ & $1_{11}$ & para $\rightarrow$ ortho & $60.130 \pm 0.080$ & $0.27397 \pm 0.00036$ & $60.029$ & $0.27351$ & $+0.2$ \\
H$_2$D$^+$ & $1_{10}$ & para $\rightarrow$ ortho & $72.49 \pm 0.11$ & $0.33029 \pm 0.00050$ & $72.452$ & $0.33011$ & $+0.1$ \\
D$_2$H$^+$ & $1_{01}$ & ortho $\rightarrow$ para & $34.960 \pm 0.040$ & $0.15929 \pm 0.00018$ & $34.918$ & $0.15910$ & $+0.1$ \\
D$_2$H$^+$ & $1_{11}$ & ortho $\rightarrow$ ortho & $49.37 \pm 0.11$ & $0.22495 \pm 0.00050$ & $49.254$ & $0.22442$ & $+0.2$ \\
D$_2$H$^+$ & $1_{10}$ & ortho $\rightarrow$ para & $58.08 \pm 0.11$ & $0.26463 \pm 0.00050$ & $57.990$ & $0.26422$ & $+0.2$ \\
H$_2$O & $1_{01}$ & para $\rightarrow$ ortho & $23.290 \pm 0.020$ & $0.106117 \pm 0.000091$ & $23.794$ & $0.10841$ & $-2.1$ \\
H$_2$O & $1_{11}$ & para $\rightarrow$ para & $38.220 \pm 0.050$ & $0.17414 \pm 0.00023$ & $37.137$ & $0.16921$ & $+2.9$ \\
H$_2$O & $1_{10}$ & para $\rightarrow$ ortho & $43.060 \pm 0.050$ & $0.19620 \pm 0.00023$ & $42.372$ & $0.19306$ & $+1.6$ \\
HDO & $1_{01}$ & -- & $15.330 \pm 0.010$ & $0.069849 \pm 0.000046$ & $15.508$ & $0.07066$ & $-1.1$ \\
HDO & $1_{11}$ & -- & $32.570 \pm 0.060$ & $0.14840 \pm 0.00027$ & $29.809$ & $0.13582$ & $+9.3$ \\
HDO & $1_{10}$ & -- & $34.940 \pm 0.050$ & $0.15920 \pm 0.00023$ & $32.496$ & $0.14806$ & $+7.5$ \\
D$_2$O & $1_{01}$ & ortho $\rightarrow$ para & $12.050 \pm 0.010$ & $0.054904 \pm 0.000046$ & $12.117$ & $0.05521$ & $-0.6$ \\
D$_2$O & $1_{11}$ & ortho $\rightarrow$ ortho & $19.110 \pm 0.020$ & $0.087072 \pm 0.000091$ & $20.259$ & $0.09231$ & $-5.7$ \\
D$_2$O & $1_{10}$ & ortho $\rightarrow$ para & $21.660 \pm 0.020$ & $0.098690 \pm 0.000091$ & $22.684$ & $0.10336$ & $-4.5$ \\
H$_2$CO & $1_{01}$ & para $\rightarrow$ para & $2.4700 \pm 0.0010$ & $0.0112541 \pm 0.0000046$ & $2.430$ & $0.01107$ & $+1.7$ \\
H$_2$CO & $1_{11}$ & para $\rightarrow$ ortho & $11.020 \pm 0.020$ & $0.050211 \pm 0.000091$ & $10.539$ & $0.04802$ & $+4.6$ \\
H$_2$CO & $1_{10}$ & para $\rightarrow$ ortho & $11.180 \pm 0.020$ & $0.050940 \pm 0.000091$ & $10.700$ & $0.04875$ & $+4.5$ \\
Li$_2$ & $J=1$ & para $\rightarrow$ ortho & $1.32900 \pm 0.00050$ & $0.0060554 \pm 0.0000023$ & $1.338$ & $0.00610$ & $-0.7$ \\
N$_2$ & $J=1$ & ortho $\rightarrow$ para & $3.9680 \pm 0.0020$ & $0.0180795 \pm 0.0000091$ & $3.979$ & $0.01813$ & $-0.3$ \\
CO & $J=1$ & -- & $3.8480 \pm 0.0020$ & $0.0175328 \pm 0.0000091$ & $3.845$ & $0.01752$ & $+0.1$ \\
\hline
\end{tabular}
\end{table}

\begin{table}
\centering
\footnotesize
\setlength{\tabcolsep}{4pt}
\caption{\textbf{Bond energies with clamped nuclei and with all particles quantum.}
$D_e$ is the energy of the separated atoms minus the clamped-nucleus molecule (CO corrected to $R_e$); $D_0$ is the energy of the finite-mass atoms minus the all-particle molecule; their difference is the zero-point energy (ZPE). All values are in cm$^{-1}$ with 1$\sigma$ statistical uncertainties, and $\Delta$ is the relative difference from the reference in \%. Li$_2$ and Be$_2$ use exact atoms, so their $D_e$ and $D_0$ are strict lower bounds; the other molecules use nonrelativistic atomic estimates with a normal mass shift. Experimental $D_0$ values are corrected to spin-orbit-averaged atoms. Scalar relativistic effects are not removed from them; calculations put these at 49 to 119~cm$^{-1}$ for C$_2$, N$_2$, CO, H$_2$O and H$_2$CO and about 5~cm$^{-1}$ for Be$_2$, each lowering the measured bond energy (Supplementary Text). Because $D_e$ is not measured directly, the reference $D_e$ is the experimental $D_0$ plus a zero-point energy from spectroscopic constants or theory (for Be$_2$ and Li$_2$, the $D_e$ of potentials fitted to measured levels), and the reference ZPE is $D_e - D_0$. Sources of all atomic and experimental values are listed in the Supplementary Text.}
\label{tab:bonds}
\begin{tabular}{lrrrrrrrr}
\\
\hline
 & \multicolumn{3}{c}{$D_e$, clamped nuclei} & \multicolumn{3}{c}{$D_0$, all particles} & \multicolumn{2}{c}{ZPE} \\
\cline{2-4}\cline{5-7}\cline{8-9}
Molecule & This work & Ref. & $\Delta$ & This work & Exp. & $\Delta$ & This work & Ref. \\
\hline
H$_2$O & $81309 \pm 27$ & $81440$ & $-0.16$ & $76739 \pm 15$ & $76802$ & $-0.08$ & $4570$ & $4638$ \\
H$_2$CO & $130305 \pm 24$ & $130918$ & $-0.47$ & $123963 \pm 46$ & $125137$ & $-0.94$ & $6342$ & $5781$ \\
C$_2$ & $51271 \pm 10$ & $51374$ & $-0.20$ & $50245 \pm 9$ & $50450$ & $-0.41$ & $1026$ & $924$ \\
N$_2$ & $79556 \pm 43$ & $79863$ & $-0.38$ & $78417 \pm 19$ & $78687$ & $-0.34$ & $1139$ & $1176$ \\
CO & $90488 \pm 38$ & $90803$ & $-0.35$ & $89464 \pm 19$ & $89722$ & $-0.29$ & $1024$ & $1082$ \\
Li$_2$ & $8506 \pm 2$ & $8517$ & $-0.13$ & $8320 \pm 1$ & $8342$ & $-0.26$ & $186$ & $175$ \\
Be$_2$ & $922 \pm 4$ & $935$ & $-1.40$ & $788 \pm 3$ & $808$ & $-2.45$ & $133$ & $127$ \\
\hline
\end{tabular}
\end{table}

%% file: sections/results.tex
\subsection*{Validation on exactly known energies}
All energies below are evaluated from the trained wavefunctions with the optimizer switched off (frozen
evaluations), with $1\sigma$ statistical uncertainties from blocking analysis. Each is a variational upper bound for
its symmetry (Table~\ref{tab:energies}); the exceptions are marked. We quote spectroscopic quantities in cm$^{-1}$
and errors of total energies in mHa (1~mHa = 219.5~cm$^{-1}$).

H$_2$, HD and D$_2$ are four-particle Coulomb problems whose exact nonrelativistic energies are known to twelve
digits~\cite{pachucki2016h2,pachucki2018hd,pachucki2019d2}. Our energies minus the exact ones are $-0.12\pm0.15$, $+0.28\pm0.15$ and
$+0.17\pm0.16$~cm$^{-1}$ (Fig.~\ref{fig:families}A). All three lie well within spectroscopic accuracy, conventionally 1~cm$^{-1}$, and within $2\sigma$ of exact. Subtracting the clamped-nucleus
H$_2$ energy, which we reproduce to within its statistical uncertainty of 1~$\mu$Ha, isolates the full energy of
nuclear motion, $10.450\pm0.001$~mHa against an exact $10.451$~mHa. That single difference contains zero-point
vibration, the finite-mass correction and every nonadiabatic coupling. The mean bond length shortens on deuteration,
$\langle R\rangle = 1.4485$, $1.4419$ and $1.4358$~bohr, because the heavier nuclei vibrate less.

The HD wavefunction also carries the permanent electric dipole moment that clamped nuclei forbid. Because the deuteron is heavier than the proton, the electrons sit slightly closer to it, by $\langle r_{pe}\rangle - \langle r_{de}\rangle = (2.946\pm0.008)\times10^{-4}\;a_0$. From the $J=0$ ground state we obtain a rotational transition dipole moment of $(8.75\pm0.06)\times10^{-4}$~D, 2.2\% above the reference value of $8.56\times10^{-4}$~D~\cite{pachucki2008hd,nelson1982}. That 2\% offset matches the spurious dipole of the labeled D$_2$ wavefunction, which bounds the systematic error from imperfect nuclear-exchange symmetry (estimator, body-frame dipole and null test in Supplementary Text).

\subsection*{The rotational spectrum from one ground state}
The lowest excitations of a molecule are rotations, and they define its nuclear-spin isomers. In water, the $J=0$
ground level is \emph{para} (proton spins antiparallel) and the lowest \emph{ortho} level, $1_{01}$ in the
asymmetric-top notation $J_{K_aK_c}$, lies $23.8$~cm$^{-1}$ higher~\cite{pickett1998jpl}. That splitting is ten times
smaller than the residual error of any single water calculation, so subtracting two independently trained
energies cannot resolve it: separately trained ortho and para wavefunctions differ by $-1\pm37$~cm$^{-1}$.

Exact rotational invariance offers another route. Because every coordinate in the ground state $\psi$ is measured in a frame that rotates with the molecule, $\psi$ has $J=0$ for any network weights. Let $\hat e_k$ be a molecule-fixed unit axis and $f=\hat z\cdot\hat e_k$ its direction cosine with the laboratory $z$ axis. Multiplying $\psi$ by $f$ produces an exact $J=1$, $M=0$ state, because the three projections $\hat u\cdot\hat e_k$ transform as a vector while $\psi$ is a scalar. The choice of axis also selects the nuclear-spin isomer: in water, exchanging the two protons reverses $\hat e_a$ and $\hat e_c$ while leaving $\hat e_b$ unchanged, so $f_a\psi$ and $f_c\psi$ are odd under proton exchange (ortho) and $f_b\psi$ is even (para), without nuclear spin entering the calculation. Most important, the energy of $f\psi$ above $\psi$ is free of the network's electronic error (Supplementary Text, Proposition~S1 and Theorem~S2):
\begin{equation}
E[f\psi]-E[\psi] \;=\; \Big\langle \frac12 \sum_{n\in\text{nuclei}}\;\sum_{\hat u\in\{\hat x,\hat y,\hat z\}}
\frac{|\nabla_n(\hat u\cdot\hat e_k)|^2}{m_n}\Big\rangle_{|\psi|^2}.
\label{eq:R2}
\end{equation}
\noindent Because $|\psi|^2$ is uniform in orientation and independent of how the molecule is turned in space, the local energy $H\psi/\psi$ drops out of the difference identically. For an exact eigenstate, Eq.~\ref{eq:R2} is Feynman's single-mode formula~\cite{feynman1954}; rotational invariance extends it to an approximate $\psi$. The right-hand side is the expectation value of a smooth, positive, purely nuclear quantity over the Monte Carlo configurations (walkers) already sampled for the ground state. For a rigid rotor it equals $B+C$, $A+C$ or $A+B$ in terms of the rotational constants $A$, $B$ and $C$; for a vibrating molecule it gives the vibrational average. Its accuracy depends only on the nuclear probability distribution of $\psi$: a bond 0.5\% too long lowers the rotational level by 1\%. Any frame that rotates with the molecule satisfies Eq.~\ref{eq:R2}; for polyatomic molecules we evaluate it in the Eckart frame~\cite{eckart1935} of the mean nuclear geometry, aligned with the principal axes $a$, $b$ and $c$.

We validated the identity where the answer is known (Table~\ref{tab:rotational}). For H$_2$ the $J=0\rightarrow1$
gap is $118.49$~cm$^{-1}$~\cite{doran2026}. Eq.~\ref{eq:R2} applied to the walkers of the $J=0$ wavefunction gives
$118.48\pm0.22$~cm$^{-1}$; training a separate $J=1$ wavefunction and subtracting the two energies
gives $118.67\pm0.20$~cm$^{-1}$. The two routes agree with each other and with the exact gap to 0.2\%.

Applied to the para-H$_2$O ground state, Eq.~\ref{eq:R2} gives all three $J=1$ levels and hence all three rotational
constants. The ortho--para splitting $1_{01}$ is $23.29\pm0.02$~cm$^{-1}$, against $23.79$~cm$^{-1}$ from experiment
\cite{pickett1998jpl}: 2\% low, with a statistical uncertainty more than a thousand times smaller than that of direct
subtraction. The derived constants differ from experiment by $+4$\% ($A$), $-3$\% ($B$) and $-0.6$\% ($C$)~\cite{pickett1998jpl}. In D$_2$O the nuclear statistics invert: deuterons are bosons, so the $J=0$
ground level is ortho and $1_{01}$ is para. The same calculation gives $12.05\pm0.01$~cm$^{-1}$ against
$12.12$~cm$^{-1}$~\cite{pickett1998jpl}, 0.6\% low. In both molecules the least accurate constant is $A$ ($-7$\% for D$_2$O), for rotation about the axis of smallest inertia. That constant is sensitive to the small displacement of the hydrogen nuclei off the axis, and so to how well $\psi$ captures the bend angle; a slightly long mean O--H bond contributes as well.

For diatomics, Eq.~\ref{eq:R2} reduces to
$2B=\langle 1/\mu R^2\rangle$; all-particle N$_2$ and CO give $2B$ within 0.3\% and 0.1\% of the measured
ground-state values~\cite{huber1979}. For $^{14}$N$_2$, whose nuclei are spin-1 bosons, the $J=0$ level is ortho
and $J=1$ is para. For the weakly bound Be$_2$ the same identity gives $2B=1.243$~cm$^{-1}$, 2\% above the measured
$2B_0=1.218$~cm$^{-1}$~\cite{bondybey1984}, indicating that the nuclear distribution in this very anharmonic well is slightly too compact.

Across all $J=0$ runs, the identity yields 26 rotational levels, each
compared with experiment in Table~\ref{tab:rotational}. The $J=1$ level of HD agrees with experiment to 0.1\% and that of D$_2$ is 0.3\% low; for Li$_2$, $2B$ is
0.7\% low. In the H$_3^+$ family the labeled $(0,0)$ wavefunction gives the $(1,1)$ and $(1,0)$ levels to 0.1\%,
and all six $J=1$ levels of H$_2$D$^+$ and D$_2$H$^+$, the ions whose rotational lines trace cold interstellar gas,
lie within 0.2\%. The water isotopologues have larger errors because of the bend angle of $\psi$ ($106^\circ$ in
H$_2$O, $109^\circ$ in HDO and $102^\circ$ in D$_2$O): the levels that involve rotation about the $a$ axis ($1_{11}$ and $1_{10}$) are
off by up to 9\%.

\subsection*{Nuclear statistics as a choice of symmetry}
\placefig{\FigHthree}%
In H$_3^+$, nuclear statistics decide which level is physical. With its three protons labeled as
distinguishable particles, the ground state is the $(0,0)$ level in the standard $(J,G)$ notation~\cite{lindsay2001}, which the Pauli principle
forbids to real H$_3^+$. Our labeled calculation reaches that level to within $0.43\pm0.16$~cm$^{-1}$ of its
reference, and its deuterated isotopologues to within 1.1~cm$^{-1}$ (Figs.~\ref{fig:families}B and~\ref{fig:h3plus}A). The lowest level
real H$_3^+$ can occupy is $(1,1)$, 64.126~cm$^{-1}$ higher~\cite{markus2019}. We compute it directly by changing
only the symmetry of the ansatz: the three protons become identical fermions with their own Pfaffian (two spins up,
one down), and the exact $J=1$, $M=0$ form is imposed. The result, $-1.3231051\pm0.0000018$~Ha, lies
$9.0\pm0.4$~cm$^{-1}$ above the reference for this level~\cite{muolo2018} (a non-variational estimate good to
about 1~cm$^{-1}$) and 61~cm$^{-1}$ below the lowest published variational energy for it,
$-1.322826$~Ha~\cite{muolo2018}. It is a variational bound for the allowed level that uses no measured input.
The labeled route, the $(0,0)$ energy plus the empirical $(0,0)\rightarrow(1,1)$ offset from a fit to measured
levels~\cite{lindsay2001,markus2019}, lies 8.6~cm$^{-1}$ lower and closer to the reference, but it relies on that
fitted offset. A fermionic run of equal training length without the exact $J=1$ form lay twice as far above the reference.

\subsection*{Isotope chemistry from the masses alone}
With clamped nuclei all isotopologues share one electronic energy, so every isotope effect is nuclear motion. Here it
follows from the Hamiltonian with only the masses changed (Fig.~\ref{fig:families}).
The reactions H$_3^+$ + HD $\rightarrow$ H$_2$D$^+$ + H$_2$ and its two successors to D$_3^+$ drive deuterium
enrichment in cold interstellar clouds. Their energies, $-149.45\pm0.31$, $-118.80\pm0.37$ and
$-150.96\pm0.38$~cm$^{-1}$ (Tables~\ref{tab:reactions} and~\ref{tab:units}, Fig.~\ref{fig:h3plus}B), agree with values built from
reference energies to within 0.5~cm$^{-1}$, inside $1.3\sigma$. The references are assembled from the clamped-nucleus energy~\cite{pavanello2009}, zero-point energies and mass-scaled diagonal corrections (Table~\ref{tab:energies}). The four ions use runs trained identically for 10,000 steps (Table~\ref{tab:chain}), so their small common error cancels, and H$_3^+$ is placed in its allowed $(1,1)$
level.

In temperature units the three reaction energies are 215, 171 and 217~K, each 16 to 17~K smaller than the 232, 187 and 234~K used in
astrochemical models~\cite{ramanlal2004}. Both sets refer to the same states, but the model values are built from zero-point energies alone, each measured from the potential minimum of its own species, and omit the mass dependence of the adiabatic (finite-mass) correction. For the diatomic half of the reaction that omission is known exactly: $E(\text{H}_2)-E(\text{HD})$ is 317.56~cm$^{-1}$ from the exact all-particle energies~\cite{pachucki2016h2,pachucki2018hd}, compared with 286.61~cm$^{-1}$ from zero-point energies alone. The ionic half shifts by 19~cm$^{-1}$ in the opposite direction (our estimate, from the mass-scaled diagonal corrections of the assembled references), leaving the reaction 11.6~cm$^{-1}$ (17~K) less exothermic.

All-particle water, a thirteen-particle Coulomb problem, lies $1.14\pm0.07$~mHa above its assembled reference
\cite{caffarel2016,hewitt2005,valeev2003}, and the same network with clamped nuclei lies
$1.17\pm0.12$~mHa above its clamped-nucleus reference (Fig.~\ref{fig:families}C). The all-particle error is therefore almost entirely electronic: treating the nuclei as quantum particles changes the error by $-0.03\pm0.14$~mHa (this difference does not include the uncertainty of the reference's zero-point and diagonal-correction terms). Deuteration lowers the energy by $2.55\pm0.10$~mHa (HDO) and
$5.54\pm0.11$~mHa (D$_2$O), 88\% and 94\% of the expected shifts~\cite{hewitt2005} (Fig.~\ref{fig:families}C).

\subsection*{Electron correlation and nuclear motion together}
\placefig{\FigDzero}%
The bond of Be$_2$ comes entirely from electron correlation and is notoriously hard to converge. Measured from exact
atoms, we obtain $D_e = 921.8\pm3.8$~cm$^{-1}$ with clamped nuclei and $D_0 = 788.4\pm3.4$~cm$^{-1}$ with all
particles quantum. These are 98.6\% of the $D_e$ and 97.6\% of the $D_0$ of the potential fitted to the measured
levels~\cite{merritt2009,meshkov2014} (Table~\ref{tab:bonds}, Figs.~\ref{fig:d0} and~\ref{fig:be2}). Both are lower
bounds, because the molecular energies are variational and the atoms exact. The multireference C$_2$ molecule,
computed with all 14 particles quantum, dissociates at $D_0 = 50{,}245\pm9$~cm$^{-1}$, 99.6\% of the measured
value~\cite{borsovszky2021}.

For every molecule computed both ways, $E(\text{all-particle})-E(\text{clamped-nucleus})$ gives the complete energy of
nuclear motion (Table~\ref{tab:nuclear}). For Be$_2$ it is $2.450\pm0.023$~mHa, within 0.03~mHa ($1.3\sigma$) of the
zero-point energy plus finite-mass shift of the reference calculation~\cite{koput2026}, 2.42~mHa. H$_2$, Li$_2$ and H$_2$O agree just as closely, within 0.06~mHa of their spectroscopic values. For N$_2$ and CO the difference lies $0.14\pm0.21$ and $0.24\pm0.19$~mHa
below the spectroscopic value, and for C$_2$ 0.55~mHa above it. Clamped-nucleus accuracy is not the principal motivation of this work; at these sizes we consider that problem
largely solved already~\cite{pfau2020,vonglehn2023,pfau2024,li2024lapnet,gao2026nucleonet}. We present our
clamped-nucleus energies, obtained with a limited iteration budget and no pretraining, as a validation of the
method on many systems. Our results (Table~\ref{tab:neural}) are within 1.1~mHa of the best published
neural-network energies for H$_2$O, NH$_3$, CH$_4$, N$_2$ and CO and within 0.04~mHa for LiH and Li$_2$, lie
0.8~mHa below the published value for C$_2$, and include Be$_2$, which none of these methods reports.

\subsection*{Larger molecules}
The method also runs on larger molecules, with errors that grow with size. All-particle CH$_4$ was run in the laboratory frame, without exact rotational symmetry: an exact $J=0$ state of
its four equivalent protons needs the symmetry-projected construction of the Supplementary Text, which we have not
implemented. Its energy of nuclear motion is 1.7~mHa above the expected value. For all-particle formaldehyde (20
particles), the rotational levels lie 2--5\% above experiment (Table~\ref{tab:rotational}), and an otherwise
identical run in the laboratory frame ends $1.4\pm0.4$~mHa higher. The 27-particle Zundel cation H$_5$O$_2^+$ trains stably through a full 8,000-step run. No reference energy
exists for it, so we test it against our own clamped-nucleus calculation: its energy of nuclear motion is
$5.2\pm1.0$~mHa above the zero-point energy from vibrational calculations~\cite{vendrell2007} plus a diagonal
correction of 5.6~mHa that is our own Hartree--Fock estimate. The all-particle energy was still falling during its evaluation (Methods), so this excess is an upper estimate (Table~\ref{tab:nuclear}).

\subsection*{Limitations and outlook}
The symmetry that makes the method exact also limits which states it can reach. Diatomic inputs that depend only on
the distances along and away from the bond give $\Sigma^+$ states. Ground states of $\Sigma^-$ symmetry, such as
the $^3\Sigma_g^-$ levels of B$_2$ and O$_2$, need a factor that is odd under reflection through a plane containing
the bond, analogous to the exact $J=1$ form used here, and $\Pi$ states need the corresponding projection about the
bond axis. Diboron is a natural first target: its bond, like those of C$_2$ and Be$_2$, is strongly multireference.
For molecules with several equivalent nuclei, such as NH$_3$ and CH$_4$, labeling is exact only when the true ground
level is Pauli-allowed; the general case requires a projection over the molecular symmetry group
\cite{longuethiggins1963,bunker1998} (Supplementary Text), which we have not yet implemented.

The remaining errors are largest where the nuclear distribution is hardest to learn. The bend of the water
isotopologues limits their $A$-dependent rotational levels, and a bound on the anharmonic nuclear envelope was
needed to keep LiH and LiD stable (Supplementary Text). Where the nuclear distribution is well converged, what
remains is electronic: for N$_2$ and CO the 0.3\% shortfall in $D_0$ equals that of the clamped-nucleus $D_e$
(Table~\ref{tab:bonds}). Longer training, better-conditioned nuclear parameters and the frame choice are the obvious
paths for future work.

Finally, the calculations are nonrelativistic. Relativistic and QED corrections are already comparable to our errors
for the hydrogen series (0.73~cm$^{-1}$ in $D_0$) and grow with nuclear charge, so comparisons with experiment
beyond spectroscopic accuracy, or for heavier elements, will need them as perturbative corrections to the
all-particle wavefunction. The Hamiltonian also contains no spin-dependent terms, so fine and hyperfine structure,
which couple the electron and nuclear spins to each other and to the rotation, are absent. Including them needs
spin-dependent terms in the Hamiltonian and spin-coupled states in the ansatz. We have tested this for the fine
structure of hydrogen, but it was too costly for the calculations reported here and is left to future work.
Vibrationally excited states and higher rotational levels, which an exact-symmetry ansatz
can target through orthogonality or symmetry constraints, are a further step.

%% file: sections/backmatter.tex
\section*{Acknowledgments}
\paragraph*{Funding:}
This work was supported by NVIDIA. A.~L.\ is supported by the U.S. Department of Energy, Office of Science, Office of Nuclear Physics, under Contract No.~DE-AC02-06CH11357, through the DOE Early Career Research Program, and through the STREAMLINE 2 Collaboration Award. A.~L.\ also acknowledges support from grant PID2023-147458NB-C21, funded by MICIU/AEI/10.13039/501100011033 and by the European Union through the European Regional Development Fund (ERDF).
\paragraph*{Author contributions:}
C.A. and A.L., with coauthors, developed the all-particle neural-network quantum Monte Carlo method on which this
work builds~\cite{adams2021}, implemented it in JAX and first applied it to molecules with clamped nuclei
(unpublished). C.A. designed and ran all experiments and implemented all GPU optimizations. K.L.K.L. calculated
the theoretical reference values, guided the experiments and helped frame the significance of the work.
\paragraph*{Competing interests:}
C.A. and K.L.K.L. are employees of NVIDIA.
\paragraph*{Data, code and materials availability:}
Trained wavefunctions, configurations, training histories and frozen evaluations for every run are archived
at~\cite{hfdata}. The code is available from the authors on request and will be released as open source.
No physical materials were generated in this work.

\subsection*{Supplementary materials}
Materials and Methods\\
Supplementary Text\\
Figs. S1 to S5\\
Tables S1 to S9\\
References \textit{(75--101)}\\

%% file: sections/supplement_front.tex
\newpage
\renewcommand{\thefigure}{S\arabic{figure}}
\renewcommand{\thetable}{S\arabic{table}}
\renewcommand{\theequation}{S\arabic{equation}}
\renewcommand{\thepage}{S\arabic{page}}
\setcounter{figure}{0}
\setcounter{table}{0}
\setcounter{equation}{0}
\setcounter{page}{1}

\begin{center}
\section*{Supplementary Materials for\\ \scititle}
Corey~Adams$^{\ast}$,
Alessandro~Lovato,
Kelvin~Lee\\
\small$^\ast$Corresponding author. Email: coreya@nvidia.com
\end{center}

\subsubsection*{This PDF file includes:}
Materials and Methods\\
Supplementary Text\\
Figures S1 to S5\\
Tables S1 to S9

\newpage

%% file: sections/methods.tex
\subsection*{Materials and Methods}

\subsubsection*{Jastrow factor}
The Jastrow factor carries every analytic property of the Coulomb problem that we impose: the two-body coalescence conditions, the decay of the electrons away from the nuclei, and the binding of the nuclei to each other. The network carries none of them, and the inputs enforce this division of labor: every learned input is smooth at every coalescence that involves an electron (Lemma 1), so the cusps are owned entirely by $J$ and hold exactly for any network weights. $J$ is a sum of four terms, \[
J = J_{\mathrm{cusp}} + J_{\mathrm{env}} + J_{\mathrm{nuc}} + J_{\mathrm{pair}} .
\]

\emph{Kato cusp.} For every pair of particles $i<j$, with charges $q_i, q_j$, masses $m_i, m_j$ and reduced mass $\mu_{ij} = m_i m_j/(m_i+m_j)$, \begin{equation}
J_{\mathrm{cusp}} = \sum_{i<j} \frac{a_{ij}\, r_{ij}}{1 + b_{t(ij)}\, r_{ij}}, \qquad
a_{ij} = \frac{\mu_{ij}\, q_i q_j}{1 + \ell_{ij}}, \qquad
\ell_{ij} = \begin{cases} 1 & \text{identical fermions, same spin}\\ 0 & \text{otherwise.}\end{cases}
\label{eq:J1}
\end{equation} $b_t > 0$ is learnable (a softplus), one per pair type $t$. It sets where the term saturates and leaves the slope at contact, $a_{ij}$, unchanged. Table~\ref{tab:cusp} lists the coefficients this single rule produces.

The electron--nucleus slope is the finite-mass Kato value, $-Z\mu$, not $-Z$; with clamped nuclei ($m_A\to\infty$) it reduces to $-Z$. For two protons $a \approx 918$ (labeled) or $459$ (identical, same spin): a very steep repulsion, which saturates at $a/b$ and so remains bounded.

\textbf{Proposition J1 (finite local energy at two-body coalescence).} Write $\psi = e^{J}\,\Psi$, where $\Psi = e^{J - J_{\mathrm{cusp}} + F} A$ collects everything else. Suppose $\Psi$ is $C^1$ in the relative coordinate $\mathbf r = \mathbf x_i - \mathbf x_j$ at $\mathbf r = 0$, and that it is either nonzero there ($\ell = 0$) or vanishes linearly, $\Psi \approx \mathbf c\cdot\mathbf r$ ($\ell = 1$, forced for identical same-spin fermions by antisymmetry). Then the $1/r$ divergence of the local energy $E_L = H\psi/\psi$ cancels exactly if and only if $a_{ij}$ is given by Eq.~\ref{eq:J1}.

\emph{Proof.} Near coalescence, the kinetic energy of the pair splits into center-of-mass and relative parts, and the relative part is $-\nabla_{\mathbf r}^2/(2\mu)$. The only singular contributions to $E_L$ are then \[
-\frac{1}{2\mu}\Big[\nabla^2 J_{\mathrm{cusp}} + 2\,\nabla J_{\mathrm{cusp}}\!\cdot\!\nabla\ln\Psi\Big] + \frac{q_iq_j}{r} + O(1).
\] From Eq.~\ref{eq:J1}, $\nabla J_{\mathrm{cusp}} = a\,\hat{\mathbf r} + O(r)$ and $\nabla^2 J_{\mathrm{cusp}} = 2a/r + O(1)$. For $\ell = 0$, $\nabla\ln\Psi$ is bounded, so the bracket is $2a/r + O(1)$, and the divergence cancels if and only if $a = \mu q_iq_j$. For $\ell = 1$, $\nabla \ln\Psi = \mathbf c/(\mathbf c\cdot\mathbf r) + O(1)$, so $\hat{\mathbf r}\cdot\nabla\ln\Psi = 1/r + O(1)$. The bracket is then $4a/r + O(1)$, and the divergence cancels if and only if $a = \mu q_iq_j/2$. $\square$

This is Kato's condition in its generalized form, $a = \mu q_iq_j/(\ell+1)$ for a pair whose relative wavefunction starts at angular momentum $\ell$~\cite{kato1957,pack1966}. With labels fixed during sampling, distinct species and opposite spins are not antisymmetrized against each other, so $\ell = 0$ for those pairs. Same-spin identical fermions are antisymmetric in the pair coordinate, so $\ell = 1$. The rule applies to nuclei in the same way as to electrons. Identical nuclei given distinct labels have $\ell = 0$ by construction; identical bosonic nuclei would also take $\ell=0$, though every deuteron calculation here uses labeled nuclei.

\textbf{Lemma 1 (the learned part is smooth at coalescence).} Every input to the transformer, correlator and Pfaffian is a $C^1$ function of the pair separation at $r_{ij} = 0$ for every pair that includes an electron: it contains no term linear in $|\mathbf r_{ij}|$. Specifically:

\begin{itemize}
\item
  displacement vectors $\mathbf x_i - \mathbf x_j$ and $\mathbf x_i - \mathbf R_A$ are linear, hence smooth;
\item
  softened distances $\sqrt{r^2 + s^2}$, with $s > 0$, are analytic;
\item
  the radial ladder $\phi_s(r) = r^2/(s+r) = r^2/s - r^3/s^2 + \dots$ has zero slope at contact;
\item
  spin and species labels are constant.
\end{itemize}

Raw distances $|\mathbf r|$ are never used as inputs. All network operations (linear maps, smooth activations, attention, RMS normalization, Pfaffians of smooth entries) preserve $C^1$. Hence $\Psi$ satisfies the hypothesis of Proposition J1 for every set of weights, wherever the antisymmetric factor $A$ does not vanish identically.

What Proposition J1 does not cover:

\begin{itemize}
\item
  \emph{Nodes of $A$.} $E_L$ diverges on the nodal surface, as for any fermionic trial function. The divergence is integrable and does not bias the energy.
\item
  \emph{Three-particle coalescences.} There the exact wavefunction contains Fock's logarithmic terms, $r^2\ln r$, which no term here represents. $E_L$ remains bounded but is not smooth there. The effect on the energy is of second order and is part of the variational error.
\end{itemize}

\emph{Electron envelope.} Each electron $l$ is bound to the nuclei by \begin{equation}
J_{\mathrm{env}} = \sum_{l\in e} \ln \sum_A \exp\!\big[-q_A(r_{lA})\big], \qquad q_A(r) = \sigma_{\tau_A}\,\frac{b\,r^2}{1+b\,r}, \qquad \sigma_\tau, b > 0.
\label{eq:J2}
\end{equation} Two properties fix its form. First, it is cusp-neutral: $q_A'(0) = 0$, so $J_{\mathrm{env}}$ adds nothing to the slopes set by Eq.~\ref{eq:J1}. Second, it has the exact asymptotic form: $q_A(r) = \sigma r - \sigma/b + O(1/r)$, so $\psi \sim e^{-\sigma r}$ as one electron leaves the molecule. The exact one-electron tail is $e^{-\sqrt{2I}\,r}$, with $I$ the first ionization energy. Because $\sigma$ is variational (one per nuclear species, initialized at $|Z|$), the ansatz can represent the exact tail exponent but does not impose it.

The log-sum-exp makes each electron decay relative to its nearest nucleus, smoothly, with no hard assignment of electrons to atoms.

\emph{Nuclear well.} Each pair of nuclei of type $t$ carries \begin{equation}
J_{\mathrm{nuc}} = \sum_{A<B} \ln \sum_k w_{tk} \exp\!\Big[-\tfrac{\kappa_{tk}}{2} d^2 - c_{3,tk}\, d^3 - c_{4,tk}\, d^4\Big], \qquad d = R_{AB} - r_{0,tk}, \qquad \kappa, c_4 > 0.
\label{eq:J3}
\end{equation}

Positivity of $c_4$ (a softplus) guarantees that the exponent tends to $-\infty$ as $R_{AB}\to\infty$, whatever the sign of the cubic term, so $J_{\mathrm{nuc}}$ confines every internuclear distance. The cubic term gives the well its physical asymmetry, steeper on compression than on stretching. At moderate stretch a negative cubic term can still raise a barrier beyond which $|\psi|$ grows before the quartic term takes over; in later runs a lower bound on $c_4$ removes this barrier (Supplementary Text, Proposition~S3).

Because $J_{\mathrm{nuc}}$ depends on the raw distance $R_{AB}$, it is not smooth at $R_{AB} = 0$ and adds $\kappa r_0 - 3c_3r_0^2 + 4c_4r_0^3$ per component to the internuclear slope of Eq.~\ref{eq:J1}. The body frame is also singular where two of its anchor nuclei coincide. The nucleus--nucleus cusp is therefore approximate, and Proposition J1 and Lemma 1 hold strictly only for pairs that include an electron. This has no practical effect, because $|\psi|^2$ vanishes long before two nuclei meet: the smallest internuclear distance among the 16,000 final walkers is 0.89~bohr in H$_2$, 0.93~bohr in H$_3^+$ and 1.35~bohr in H$_2$O.

In polyatomics with bend coupling, a bounded bilinear term $-\rho\sqrt{\kappa_{AB}\kappa_{AC}}\,(R_{AB}-\bar R)(R_{AC}-\bar R)$ couples the two bonds that meet at a nucleus, and $|\rho| < 0.95$ keeps the quadratic form positive definite.

The parameters start at the experimental bond length and harmonic force constant and are then optimized, so the variational principle sets the converged distribution: H\textsubscript{2}, HD and D\textsubscript{2} start from the same $r_0$ and $\kappa$ and converge to different $\langle R\rangle$.

\emph{Learned pair correction.} \begin{equation}
J_{\mathrm{pair}} = \sum_{i<j} c_t \tanh\!\Big[\mathrm{MLP}_t\big(\sqrt{r_{ij}^2 + s_t^2}\big)\Big],
\label{eq:J4}
\end{equation} with one small network per pair type. It is bounded ($|J_{\mathrm{pair}}| \le \sum |c_t|$), even and analytic in $\mathbf r_{ij}$, so it cannot alter a cusp. Its last layer is initialized to zero, so it is an exact no-op at the start of training.

\textbf{Proposition J2 (normalizability).} With the production settings, $\int |\psi|^2 < \infty$ over the internal coordinates (all particle coordinates relative to their centroid), for every set of network weights.

\emph{Proof sketch.} Bound each factor of $|\psi| = e^{J + F}|A|$:

\begin{enumerate}
\item
  $J_{\mathrm{cusp}} \le \sum_{a_{ij}>0} a_{ij}/b_{ij}$, a constant, because repulsive terms saturate and attractive terms are non-positive.
\item
  $J_{\mathrm{pair}}$ is bounded by its tanh.
\item
  $F$ is bounded. The correlator ends in a row-wise RMS normalization (parameter-free; every Set-Transformer block normalizes its output), so the input to its final linear read-out has fixed norm.
\item
  $|A|$ grows at most polynomially in the particle coordinates. The pairing entries are bounded by $e^{8}$; the single-particle orbitals are MLPs of the features, and so grow at most linearly; a Pfaffian is a polynomial in its entries.
\item
  $J_{\mathrm{env}} \le -\sigma_{\min}\sum_l \min_A r_{lA} + \text{const}$, and $J_{\mathrm{nuc}} \le -\sum_{A<B} c_4 R_{AB}^4 + O(R_{AB}^3)$.
\end{enumerate}

So $|\psi|^2$ is bounded by a polynomial times $\exp(-2\sigma_{\min}\sum_l \min_A r_{lA} - 2c_4\sum_{A<B} R_{AB}^4)$. That is integrable over the internal coordinates: the nuclei are confined to each other by the quartic term, and each electron to the nuclei by the exponential. $\square$

So the variational principle applies to every network the optimizer can reach, and no energy is ever computed for an unnormalizable trial state.

\emph{Clamped nuclei.} The clamped-nucleus calculation keeps Eq.~\ref{eq:J1} for electron pairs. Its electron--nucleus slope is exactly $-Z_A$, and Eq.~\ref{eq:J2} uses learned weights over the fixed nuclear sites. $J_{\mathrm{nuc}}$ is absent. Propositions J1 and J2 hold unchanged, with nuclear positions as parameters.

We tested the cusps numerically on the trained all-particle H$_2$O wavefunction. The spherically averaged slope of $\ln|\psi|$ at contact, evaluated by finite differences on 64 walkers, is $0.4999$ for an opposite-spin electron pair ($a = 1/2$), $-0.99947$ for electron--proton ($-0.99946$) and $-7.99974$ for electron--oxygen ($-7.99973$). The proton--oxygen and proton--proton slopes sit 0.5\% and 1.9\% above Eq.~\ref{eq:J1}, as expected from $J_{\mathrm{nuc}}$.

\subsubsection*{Network inputs and architecture}
\emph{Particle features.} Each particle starts with a feature row that contains its displacements from each nucleus in the molecular frame; smooth functions of those distances, $r^2/(s+r)$, at four length scales $s$ (0.1 to 3~bohr; up to 7.3~bohr for Li and Be); the same functions averaged over the other electrons, separately for same spin and opposite spin; and its spin and species. The centroid that defines the frame's origin is unweighted: it needs no masses, and any origin that moves with the particles would serve.

\emph{Pair features and transformer.} Each pair of particles has its own features: the separation vector, two smooth functions of the distance, and the two spins. Three transformer layers then let every particle attend to every other. The pair features enter as a learned bias on the attention weights, so how strongly two particles interact can depend directly on how far apart they are. The transformer treats all particles alike: permuting the input records permutes the output rows in the same way, and species and spin are input channels like any other.

\emph{Correlator.} The correlator $F$ is a small permutation-invariant network (a Set Transformer~\cite{lee2019settransformer}) that turns the whole set of output features into one number. It describes correlation that does not depend on the sign of the wavefunction.

\emph{Pfaffians.} For each set of $n$ identical fermions we build an antisymmetric $n\times n$ matrix whose entry $(i,j)$ is a learned function of $h_i$ and $h_j$. For electrons we extend it with learned single-particle orbitals (as many as there are electrons in most systems), following Bajdich \emph{et al.}~\cite{bajdich2008}, and take its Pfaffian. We sum four such Pfaffians per block. The electron Pfaffian covers all electrons of both spins (for all-particle Li$_2$, separate Pfaffians for each spin and a single term). Two identical same-spin nuclei share a Pfaffian block, combined with the antisymmetric $J=1$ construction below. We do this for ortho water and for the two same-spin protons of H$_3^+$, whose third proton is distinguished by its spin label; that is exact for a spin-independent Hamiltonian. Labeled nuclei each carry their own species label and enter no Pfaffian.

\emph{Exact $J=1$ states.} Directly trained states with one unit of angular momentum use exact $J=1$, $M=0$ forms. For H$_2$ the rotation-invariant network is multiplied by the direction cosine of the bond with the laboratory $z$ axis. In ortho water the proton spins form a triplet, so the spatial wavefunction must be odd under exchange of the two protons. Because the body frame is anchored on those same protons, exchanging them also reverses two of the frame's axes. We handle both transformations at once with
\[
\psi \;=\; (\hat z\cdot\hat e_a)\,\big[\Phi(\mathbf y)-\Phi(\mathbf y')\big],
\]
where $\mathbf y'$ are the body-frame coordinates rotated by $\pi$ about the bisector. Exchanging the two protons reverses $\hat e_a$ and maps $\mathbf y\leftrightarrow\mathbf y'$ with the two proton records interchanged. Because the two protons share a species and a spin label, their Pfaffian makes $\Phi$ odd under that record interchange, leaving the bracket unchanged. The product with $\hat z\cdot\hat e_a$ is therefore odd under proton exchange, and the direction cosine makes it an exact $J=1$, $M=0$ state. This single-axis form neglects admixture of the other two body axes (Coriolis coupling). We use it for ortho water and for the Pauli-allowed $(1,1)$ level of H$_3^+$.

\subsubsection*{Sampling}
Configurations are drawn from $|\psi|^2$ by random-walk Metropolis sampling with Gaussian proposals whose width is
set per species, because electrons, protons and heavier nuclei are confined on different length scales (for water:
0.06~bohr for electrons, 0.08~bohr for protons and oxygen, 0.057~bohr for deuterons). Each proposal moves a random
fraction of the particles, between 10\% and 100\% depending on the system, and 150--1,500 proposals separate
consecutive optimization steps. Spin and species labels are fixed: the Hamiltonian conserves them. Training uses
16,000 walkers on four GPUs (8,000 for all-particle H$_5$O$_2^+$). The wavefunction, local energies and optimizer
are evaluated in double precision and the Metropolis walk in single precision; Laplacians use a forward-mode
Laplacian.

\subsubsection*{Optimization}
The energy is minimized with SPRING~\cite{goldshlager2024}, a natural-gradient method with momentum whose linear
system is solved in the space of the sampled configurations, which is much smaller than the
$1.3$--$4.2\times10^5$ parameters~\cite{chen2024minsr}. With $\bar O$ the centered matrix of
log-derivatives of $\psi$ over $N$ walkers (scaled by $N^{-1/2}$) and
$\epsilon = 2N^{-1/2}(E_L-\langle E_L\rangle)$, each step is
\begin{equation}
\phi_k = \mu\,\phi_{k-1} + \bar O^{\mathsf T}\big(\bar O\bar O^{\mathsf T}+\lambda\big)^{-1}
\big(\epsilon-\mu\,\bar O\phi_{k-1}\big),\qquad
\theta \leftarrow \theta - \delta_k\,\phi_k\big/\sqrt{1-\mu^{2k}},
\label{eq:spring}
\end{equation}
\noindent with damping $\lambda = 5\times10^{-4}$ and momentum $\mu$ annealed from 0.9 to 0.6. The step size
$\delta_k$ follows a schedule (warm-up to $3\times10^{-3}$, annealing to $5\times10^{-5}$) and is
gated by a trust region on the wavefunction: a step is accepted only if the overlap between the new and old
wavefunctions on the current walkers exceeds a threshold that rises from 0.98 to 0.995. Otherwise the step is
halved up to five times and then rejected. The first trial step is chosen from the leading-order overlap loss,
$\delta^2\lVert\bar O\,\phi_k\rVert^2/2$, at no extra cost. No quantity is clipped at any stage.

The nuclear-well parameters (Eq.~\ref{eq:J3}) describe slow, stiff coordinates that a shared natural-gradient
step updates poorly. After step 1,000 they are separated from Eq.~\ref{eq:spring} and updated every fourth step by a
damped, saddle-free Newton step on the reweighted energy of the current walkers. A Newton step is accepted only if
the reweighted energy falls and the effective sample size remains above half the walkers; steps are capped and
damped by a factor of 0.3, and in some runs each eigendirection of the gradient is shrunk according to its statistical noise.

Every system is trained from random initialization, with no pretraining, until converged. The only runs initialized from earlier checkpoints are continued runs resuming their own training and the directly trained $J=1$ state of H$_2$, which starts from the $J=0$ weights.

\subsubsection*{Frozen evaluation}
Reported energies come from separate evaluations of the final weights with the optimizer switched off: 64,000
walkers, 1,200 Metropolis proposals between samples and 68--1,000 samples per evaluation, of which the first 10 are
discarded. Statistical uncertainties come from
blocking analysis; where two or more independent evaluations exist, they are combined by inverse variance and the
uncertainty is inflated by the Birge ratio when they disagree. The Metropolis acceptance rate is between 0.45 and
0.82. Successive samples are nearly independent: the integrated autocorrelation time of the sample energies is
below 1.8 samples in every evaluation except clamped-nucleus N$_2$ (2.5, from 87 samples) and all-particle
H$_5$O$_2^+$ (about 7). Over the 59 evaluations, the difference between the mean energies of the first and second
halves has a root-mean-square of 0.94 standard errors, as expected without drift. The two all-particle
H$_5$O$_2^+$ evaluations are the exception: their energy falls by about 3~mHa from the first half to the second,
so that energy is not equilibrated and is an upper estimate; its uncertainty is the standard error multiplied by
the square root of the autocorrelation time, because blocking cannot resolve a correlation that long in 116 samples.

%% file: sections/supplementary_text.tex
\subsection*{Supplementary Text}
\subsubsection*{Rotational levels from a single $J=0$ wavefunction}
Multiplying an exactly rotation-invariant ground state $\psi$ by the direction cosine of a molecule-fixed axis produces an exact $J=1$ trial state. Because the orientation of $|\psi|^2$ is uniform in space, the local energy $H\psi/\psi$ drops out of the energy difference between the two states, leaving an expectation value over the nuclear coordinates alone. This section proves that identity (Eq.~\ref{eq:R2} of the main text), establishes what it bounds in each symmetry sector, and describes how the estimator is evaluated on walkers. Atomic units
($\hbar=m_e=1$) are used throughout; $m_n$ are particle masses.

\paragraph*{Setting and assumptions.}
Let $X=(\mathbf x_1,\ldots,\mathbf x_N)\in\mathbb R^{3N}$ be the coordinates of all particles, electrons and
nuclei, and $H=-\sum_n\nabla_n^2/2m_n+V(X)$ the Coulomb Hamiltonian. $H$ commutes with rigid rotations and
translations, with inversion $E^\ast$ ($X\to-X$) and with permutations of identical particles. Proper rotations act
as $(U(R)\Phi)(X)=\Phi(R^{-1}X)$ and are generated by the total angular momentum $\mathbf J$. Let $\psi$ be a real
trial function and $\langle g\rangle=\int\psi^2g/\int\psi^2$. We assume:
(A1) exact rotational invariance, $\psi(RX)=\psi(X)$ for every proper rotation, which the body-frame ansatz
satisfies for any weights;
(A2) an equivariant molecule-fixed frame, meaning a map from the nuclear coordinates to an orthonormal right-handed frame
$F(X)=[\hat e_a\,\hat e_b\,\hat e_c]$ with $F(RX)=RF(X)$, smooth outside a set of measure zero and translation
invariant;
(A3) regularity, $\int\psi^2|\nabla_nf|^2<\infty$ for the functions $f$ below, with vanishing boundary terms in integration
by parts;
(A4) where stated, $\psi$ is even under proton exchange $P$ and under inversion.
Both the bond-bisector frame of the ansatz and the Eckart frame~\cite{eckart1935} satisfy (A2). The evaluation frame $F$ need not coincide with the frame used inside $\psi$; the polyatomic levels in Table~\ref{tab:rotational} use the Eckart frame of the walkers' mean geometry, aligned with its principal axes.
For each body axis $k$ and lab unit vector $\hat u$ define $f_k^{\hat u}=\hat u\cdot\hat e_k$ and
$f_k=f_k^{\hat z}$. These depend on nuclear coordinates only, so $\nabla_nf_k=0$ for every electron.

\paragraph*{Lemma S1 (orientation decouples).}
Under (A1) and (A2), write $X=F(X)Q$ with internal coordinates $Q=F^{\mathsf T}X$. For functions $g$ of the
orientation $\Omega=F(X)$ and $h$ of $Q$, $\langle g(\Omega)h(Q)\rangle=\langle g\rangle_{\text{Haar}}\langle
h\rangle$; in particular $\langle(\hat u\cdot\hat e_k)^2\rangle=1/3$.
\emph{Proof.} The map $X\mapsto(\Omega,Q)$ intertwines rotations of $X$ with left multiplication on $SO(3)$ and
leaves $Q$ fixed. Lebesgue measure is rotation invariant, so its image is left invariant in $\Omega$ and, by
uniqueness of Haar measure, factorizes as $d\Omega_{\text{Haar}}\otimes d\mu(Q)$. By (A1), $\psi^2$ depends on $Q$
alone. $\square$

\paragraph*{Lemma S2 (invariant local energy).}
Under (A1), $E_L=H\psi/\psi$ is rotation invariant and hence a function of $Q$ alone, because $U(R)$ commutes with
$H$. $\square$

\paragraph*{Proposition S1 ($f\psi$ has $J=1$, $M=0$).}
Under (A1) and (A2), $f_k\psi$ is an eigenfunction of $\mathbf J^2$ with eigenvalue 2 and of $J_z$ with eigenvalue
0, whether or not $\psi$ is an eigenstate of $H$.
\emph{Proof.} By (A2), $U(R)f_k^{\hat u}=(R\hat u)\cdot\hat e_k=\sum_j(R\hat u)_jf_k^{\hat e_j}$, so
$\{f_k^{\hat x},f_k^{\hat y},f_k^{\hat z}\}$ span the vector ($\ell=1$) representation of $SO(3)$; they are
linearly independent since each has mean square $1/3>0$. Multiplying by the invariant $\psi$ preserves the
representation. Rotations about $\hat z$ fix $f_k^{\hat z}$, so $J_zf_k\psi=0$. $\square$

\paragraph*{Symmetry sectors.}
For water with protons 1, 2 and oxygen O, let $p,q$ be the unit vectors from O to the protons and use the bond frame
$\hat e_a=(p-q)/|p-q|$, $\hat e_b=(p+q)/|p+q|$, $\hat e_c=\hat e_a\times\hat e_b$. Proton exchange reverses
$\hat e_a$ and $\hat e_c$ and keeps $\hat e_b$; inversion reverses $\hat e_a$ and $\hat e_b$ and keeps $\hat e_c$
(Table~\ref{tab:sectors}). $H$ commutes with $\mathbf J^2$, $J_z$, $P$ and $E^\ast$, so the variational principle
holds separately in each joint eigenspace. Under (A4) $f_a\psi$, $f_b\psi$ and $f_c\psi$ therefore bound the lowest
levels of their sectors, $1_{01}$ (ortho), $1_{11}$ (para) and $1_{10}$ (ortho). Without (A4), only
$E[f_k\psi]\ge E(1_{01})$ holds unconditionally, because $1_{01}$ is the lowest $J=1$ level of any symmetry. The
network is not constrained to be exchange or inversion symmetric; the admixture is measurable as
$s_G=\langle\psi(GX)/\psi(X)\rangle$ for $G\in\{P,E^\ast\}$, and $f_k\psi$ carries the same admixture as $\psi$
because $f_k^2$ is $G$-invariant. On the 16,000 final walkers of each run, $s_P=0.994\pm0.001$ for H$_2$O and $0.979\pm0.002$ for D$_2$O, and $s_{E^\ast}=1.000$ to within $10^{-4}$ for H$_2$O, HDO and D$_2$O.

\paragraph*{Theorem S1 (energy of a multiplied trial state).}
For real $\psi$ and real $f$ satisfying (A3),
\begin{equation}
E[f\psi]=\frac{\langle f^2E_L\rangle}{\langle f^2\rangle}
+\frac{1}{2\langle f^2\rangle}\sum_n\frac{\langle|\nabla_nf|^2\rangle}{m_n}.
\label{eq:S_identity}
\end{equation}
\emph{Proof.} The kinetic quadratic form is $\langle f\psi|T|f\psi\rangle=\sum_n(2m_n)^{-1}\int|\nabla_n(f\psi)|^2$
with $|\nabla(f\psi)|^2=f^2|\nabla\psi|^2+\psi^2|\nabla f|^2+\tfrac12\nabla(f^2)\cdot\nabla(\psi^2)$. Integration by
parts gives $\int f^2\psi(-\nabla^2\psi)=\int f^2|\nabla\psi|^2+\tfrac12\int\nabla(f^2)\cdot\nabla(\psi^2)$, so
$\langle f\psi|T|f\psi\rangle=\int f^2\psi T\psi+\sum_n(2m_n)^{-1}\int\psi^2|\nabla_nf|^2$. Adding $V$ and dividing by
$\int f^2\psi^2$ gives Eq.~\ref{eq:S_identity}. $\square$

For an exact eigenstate $E_L$ is constant and Eq.~\ref{eq:S_identity} is Feynman's single-mode
formula~\cite{feynman1954}.

\paragraph*{Theorem S2 (exact decoupling of the electronic error).}
Under (A1)--(A3), with $f=f_k^{\hat z}$,
\begin{equation}
E[f_k\psi]-E[\psi]=\langle\kappa_k\rangle,\qquad
\kappa_k=\frac12\sum_{\hat u\in\{\hat x,\hat y,\hat z\}}\;\sum_{n\in\text{nuclei}}
\frac{|\nabla_n(\hat u\cdot\hat e_k)|^2}{m_n}.
\label{eq:S_decouple}
\end{equation}
\emph{Proof.} $f_k^2$ depends on $\Omega$ alone and $E_L$ on $Q$ alone (Lemma~S2), so by Lemma~S1
$\langle f_k^2E_L\rangle=\langle f_k^2\rangle E[\psi]$. In the second term $\langle f_k^2\rangle=1/3$, and Haar
invariance makes $\langle|\nabla(\hat u\cdot\hat e_k)|^2\rangle$ independent of $\hat u$. Electrons drop out because
$\nabla_nf_k=0$ for them. $\square$

The difference $\Delta_k[\psi]=\langle\kappa_k\rangle$ is a functional of the nuclear marginal of $|\psi|^2$ alone:
the electronic error of $\psi$ cancels identically. It is not itself a bound on the true gap $G_k$. With $\psi_0$ the
exact ground state and $\rho_\psi,\rho_0$ the nuclear marginals,
\begin{equation}
\Delta_k[\psi]-G_k=\int\kappa_k\,(\rho_\psi-\rho_0)\;+\;\big(E[f_k\psi_0]-E(\text{level}_k)\big),
\label{eq:S_error}
\end{equation}
where the first term, of either sign, is first order in the error of the nuclear distribution, and the second is
non-negative and contains rotation--vibration coupling, centrifugal distortion, the electrons' share of the moment
of inertia (relative size of order $m_e/M$) and frame imperfection. For fixed $\psi$, minimizing $\Delta_k$ over
frames minimizes the rigorous upper bound $E[f_k\psi]$.

\paragraph*{Proposition S2 (frame inequality).}
At any nuclear configuration, with $I$ the nuclear inertia tensor about the nuclear center of mass, every frame
satisfying (A2) obeys
\begin{equation}
\kappa_k\ \ge\ \tfrac12\big[\operatorname{tr}I^{-1}-\hat e_k^{\mathsf T}I^{-1}\hat e_k\big],
\label{eq:S_frame}
\end{equation}
with equality if and only if the gradient of $\hat e_k$ lies in the rotational subspace (the Eckart condition). For
principal axes the right-hand side is $B+C$, $A+C$ or $A+B$.
\emph{Proof.} For $g=\hat u\cdot\hat e_k$, $\sum_n|\nabla_ng|^2/m_n=\sup_v(dg\cdot v)^2/\sum_nm_n|v_n|^2$ over
nuclear displacements $v$. Restricting $v$ to rigid rotations $v_n=\delta\omega\times r_n$ gives
$\sum_nm_n|v_n|^2=\delta\omega^{\mathsf T}I\delta\omega$ and, by (A2), $dg=\delta\omega\cdot(\hat e_k\times\hat u)$,
so $\sum_n|\nabla_ng|^2/m_n\ge(\hat e_k\times\hat u)^{\mathsf T}I^{-1}(\hat e_k\times\hat u)$. Summing over $\hat u$
with $\sum_{\hat u}(\hat e_k\times\hat u)(\hat e_k\times\hat u)^{\mathsf T}=1-\hat e_k\hat e_k^{\mathsf T}$ gives
Eq.~\ref{eq:S_frame}. $\square$

\paragraph*{Diatomics.}
For a diatomic with $f=\hat z\cdot\hat R$, the only singular set is $R=0$ (codimension three) and the rotational
gradient is the full gradient, so Eq.~\ref{eq:S_frame} holds with equality and
$\Delta=\langle1/\mu R^2\rangle$ with $\mu$ the nuclear reduced mass: the familiar $2B$ estimate, obtained as an
exact excitation energy of the trial state.

\paragraph*{Collinear configurations.}
For a triatomic every molecule-fixed frame is singular at collinear geometries ($\hat e_a$ at $\theta=0$, $\hat e_b$
and $\hat e_c$ at $\theta=\pi$), where $|\nabla f|^2\sim1/(r^2\delta^2)$ with $\delta$ the angular distance to
collinearity while the measure carries a factor $\sim\delta$; $\int\psi^2|\nabla f|^2$ then diverges
logarithmically unless $\psi$ vanishes there. Replacing $f$ by $f\,s(\theta)$, with $s$ a smooth invariant cutoff
equal to 1 below an angle $\theta_c$, preserves Propositions~S1--S2 and the parities and changes
Eq.~\ref{eq:S_decouple} only where $\theta>\theta_c$. The ground-state density of water there is suppressed by the
bending barrier, so the regularized and unregularized estimators coincide on every sampled configuration as long
as no walker reaches $\theta_c$. The largest bend angle among the 16,000 final walkers is $151^\circ$ for H$_2$O, $147^\circ$ for HDO and $138^\circ$ for D$_2$O, so any $\theta_c$ above $151^\circ$ leaves the reported values unchanged.

\paragraph*{Estimator.}
$\kappa_k$ is computed per walker by automatic differentiation of the frame with respect to the nuclear
coordinates, with nuclear masses from the run configuration, and averaged over the final walker snapshot of each run;
rotational constants follow from $A=\tfrac12(\Delta_b+\Delta_c-\Delta_a)$ and cyclic permutations. No frame
parameter is optimized: the Eckart reference is the mean geometry of the same walkers, and Eq.~\ref{eq:S_decouple}
holds for any reference. Uncertainties are a delete-one jackknife over the four independent walker sets of the snapshot.

\subsubsection*{The dipole moment of HD}
With clamped nuclei the electronic ground state of H$_2$, HD and D$_2$ has $\Sigma_g^+$ inversion symmetry and zero electric dipole moment. In all-particle HD the unequal nuclear masses break that symmetry: the deuteron stays closer to the center of mass than the proton, and the electrons follow it slightly.

Let $\mathbf x_p$ and $\mathbf x_d$ be the proton and deuteron positions, $\mathbf R = \mathbf x_p - \mathbf x_d$, $\hat{\mathbf u} = \mathbf R/R$, and $\mathbf x_{\text{mid}} = \tfrac12(\mathbf x_p + \mathbf x_d)$. With positions measured from $\mathbf x_{\text{mid}}$, the charge dipole along the bond (pointing from deuteron to proton) is
\[
O(X) \;=\; \Big(\sum_i q_i\,(\mathbf x_i - \mathbf x_{\text{mid}})\Big)\!\cdot\!\hat{\mathbf u}.
\]
Because $O$ is odd under the swap $P$ of the two nuclear positions ($\mathbf x_p \leftrightarrow \mathbf x_d$) and $\langle O\rangle$ is of order $10^{-4}$~$e\,a_0$ while $O(X)$ is of order $1$~$e\,a_0$ on individual configurations, a direct Monte Carlo average is swamped by the symmetric bulk of $|\psi|^2$. Changing variables $X \to PX$ on half the integral gives the exact identity
\begin{equation}
\langle O\rangle_{|\psi|^2} \;=\; \frac12\,\Big\langle O(X)\,\Big(1 - \frac{|\psi(PX)|^2}{|\psi(X)|^2}\Big)\Big\rangle_{|\psi|^2},
\label{eq:S_dipole}
\end{equation}
whose integrand vanishes whenever $|\psi(PX)| = |\psi(X)|$ and has about $400$ times smaller variance than $O(X)$. The same estimator applies to the electron--nucleus distance asymmetry $r_{pe} - r_{de}$, where $r_{pe}$ and $r_{de}$ are the mean distances of the two electrons from the proton and from the deuteron.

The rotational transition moment measured in spectroscopy and computed by Pachucki and Komasa~\cite{pachucki2008hd} differs from the body-frame expectation value $\langle O\rangle$ by a recoil frame term arising from the shift between the nuclear midpoint and the nuclear center of mass,
\begin{equation}
\mu_{\text{rot}} \;=\; \langle O\rangle \;-\; \lambda\,\Big\langle \frac{r_\perp^2}{R}\Big\rangle, \qquad
\lambda \;=\; \frac12\Big(\frac{1}{M_p} - \frac{1}{M_d}\Big) \;=\; 1.36087\times10^{-4},
\label{eq:S_dipole_frame}
\end{equation}
where $\mathbf r = \sum_{l\in e}(\mathbf x_l - \mathbf x_{\text{mid}})$ is the sum of the two electron positions relative to the nuclear midpoint and $r_\perp^2 = |\mathbf r|^2 - (\mathbf r\cdot\hat{\mathbf u})^2$. The mass factor $\lambda$ is that of the unitary transformation of~\cite{pachucki2008hd} (their Eqs.~10 and~11); the frame term is its action on the bond direction.

We evaluated Eqs.~\ref{eq:S_dipole} and~\ref{eq:S_dipole_frame} on the final weights of the 10,000-step HD run by continuing its 16,000 archived walkers for 240 rounds of 20 random-walk Metropolis sweeps (using the run's per-species step sizes of 0.1, 0.08 and 0.057~bohr for electrons, proton and deuteron, all particles moved at once, mean acceptance 0.75). Round means were analyzed by Flyvbjerg--Petersen blocking; the two halves of the chain agree within $1\sigma$. Using $1\;e\,a_0 = 2.541746$~D, we obtain:
\begin{itemize}
\item Body-frame dipole $\langle O\rangle$: $(6.171\pm0.027)\times10^{-4}\;e\,a_0 = (1.569\pm0.007)\times10^{-3}$~D, compared with $1.54\times10^{-3}$~D from Ko\l os and Wolniewicz~\cite{kolos1966hd}.
\item Frame term $\lambda\langle r_\perp^2/R\rangle$: $(2.729\pm0.004)\times10^{-4}\;e\,a_0$.
\item Rotational transition moment $\mu_{\text{rot}}$: $(3.442\pm0.024)\times10^{-4}\;e\,a_0 = (8.75\pm0.06)\times10^{-4}$~D, 2.2\% above the $8.56\times10^{-4}$~D of Pachucki and Komasa~\cite{pachucki2008hd}.
\item Distance asymmetry $\langle r_{pe}\rangle - \langle r_{de}\rangle$: $(2.946\pm0.008)\times10^{-4}\;a_0$, compared with $2.90\times10^{-4}\;a_0$ from Bubin \emph{et al.}~\cite{bubin2009hd}.
\end{itemize}

Because the two nuclei carry distinct labels in the network, $|\psi(PX)|$ is not forced to equal $|\psi(X)|$ even when the nuclear masses are equal. We ran the same procedure for 80 rounds on the 10,000-step H$_2$ and D$_2$ wavefunctions, where $\lambda = 0$ and every odd observable must vanish. The null-test dipoles are $(-1.61\pm0.14)\times10^{-5}\;e\,a_0$ for H$_2$ and $(+1.58\pm0.09)\times10^{-5}\;e\,a_0$ for D$_2$, each 2.6\% of the HD value, and the distance asymmetries $\langle r_{1e}\rangle - \langle r_{2e}\rangle$ are $(-4.9\pm0.2)\times10^{-6}$ and $(+4.9\pm0.2)\times10^{-6}\;a_0$. The two residuals have the same size and opposite signs, so they reflect how well each network learned the exchange symmetry of its nuclei, not a bias of the estimator. Taking this residual exchange asymmetry as the systematic uncertainty ($\pm0.04\times10^{-3}$~D on the body-frame dipole and $\pm0.2\times10^{-4}$~D on $\mu_{\text{rot}}$), both HD dipole values agree with the literature within the method's systematic error. The same runs give the mean bond lengths quoted in the main text, $\langle R\rangle = 1.4485\pm0.0002$, $1.4419\pm0.0001$ and $1.4358\pm0.0001$~bohr for H$_2$, HD and D$_2$.

\subsubsection*{A single-well nuclear envelope}
The exponent of each term of Eq.~\ref{eq:J3} is $g(d)=-\tfrac{\kappa}{2}d^2-c_3d^3-c_4d^4$, with $d=R_{AB}-r_0$.
Positivity of $\kappa$ and $c_4$ makes $g\to-\infty$ as $|d|\to\infty$, but for $c_3<0$ the exponent can have a second
maximum at $d>0$, separated from the well by a barrier. During training of all-particle LiH and LiD this
second maximum grew until walkers crossed the barrier, and the runs diverged (LiH at steps 2,295 and 2,116 after a
restart with a new seed; LiD at step 3,769). We therefore constrain
\begin{equation}
c_4 \;\ge\; \frac{(1+m)\,c_3^2}{2\kappa}, \qquad m=1 .
\label{eq:S_quartic}
\end{equation}

\noindent\textbf{Proposition S3.} \emph{Under Eq.~\ref{eq:S_quartic} with $m>1/8$, $g$ has a single stationary point,
the maximum $g(0)=0$; it increases on $d<0$ and decreases on $d>0$, so $\exp g\le1$ for every bond length.}

\noindent\emph{Proof.} $g'(d)=-d\,q(d)$ with $q(d)=\kappa+3c_3d+4c_4d^2$. The quadratic $q$ is positive for all $d$
when $9c_3^2<16\kappa c_4$, which Eq.~\ref{eq:S_quartic} implies for $(1+m)/2>9/16$, i.e.\ $m>1/8$. For $m=1$,
$\min_d q = \kappa-9c_3^2/(16c_4)\ge 7\kappa/16$. Then $g'$ has the sign of $-d$. $\square$

\noindent The bound constrains a parameter of the ansatz; no local energy or gradient is clipped. Propositions J1 and
J2 are unchanged, and the cubic term keeps its sign and the well its asymmetry. All-particle Li$_2$, N$_2$ and CO use the bound from
the first step; LiH and LiD were resumed with it from the checkpoints at steps 2,100 and 3,750, where it changed the
mean local energy by about $10^{-6}$~Ha. No other run uses it.

\subsubsection*{Exchange symmetry for several equivalent nuclei}
The body frame is anchored on three labeled nuclei, so swapping two identical anchor nuclei swaps the frame's axes as
well. For a single identical anchor pair this is handled exactly by the two-branch $J=1$ form of the main text. Larger
sets of identical nuclei are given distinct labels in this work: a labeled run then targets the lowest level of the
full Hamiltonian, which is either Pauli-allowed or, for H$_3^+$, lies an empirical spacing, fitted to measured
levels, below the allowed one.

For molecules with several equivalent nuclei, such as NH$_3$ and CH$_4$, the general construction comes from molecular
spectroscopy. The Eckart frame rotates with the molecule while staying as still as possible during vibration. A
feasible permutation of identical nuclei, one that does not break bonds, maps the Eckart frame onto itself up to an
element $g$ of the molecular symmetry group. Exact exchange symmetry then reduces to a finite projection over the
molecular symmetry group $G$:
\[
\psi(X) = \sum_{g\in G} \chi(g)\,\Phi\big(g\cdot y(X)\big),
\]
where $\Phi$ is the network with labeled nuclei, $y(X)$ are coordinates in a frame that every operation of $G$ maps onto itself, such as the Eckart frame (the bond-bisector frame of the present runs is not one), and $\chi(g)$ selects the nuclear-spin symmetry. The result is exactly $J=0$ and has the correct symmetry
under every feasible permutation. It costs $|G|$ network evaluations, and permutations that break bonds contribute
only through exponentially small tunneling overlaps~\cite{longuethiggins1963,bunker1998}. We have not implemented
this construction. For the molecules in this work the labeled body frame suffices, but the projection is what would
make nuclear-spin isomers and inversion tunneling of molecules like NH$_3$ directly computable.

Without the projection, a labeled all-particle NH$_3$ calculation would converge to the lower inversion component of $J=0$, which the Pauli principle forbids; the allowed component lies about 0.79~cm$^{-1}$ (3.6~$\mu$Ha) higher. We report no all-particle NH$_3$ energy. The $J=0$ ground level of CH$_4$ ($A_1$, nuclear spin $I=2$) is allowed.

\subsubsection*{Experimental rotational levels of Table~\ref{tab:rotational}}
All levels are for the ground vibrational state. HD, H$_2$D$^+$ and D$_2$H$^+$ are from CDMS~\cite{muller2005cdms};
the water isotopologues and H$_2$CO from the JPL catalog~\cite{pickett1998jpl}; D$_2$ from~\cite{liu2010d2}; H$_2$
from~\cite{doran2026}; H$_3^+$ from~\cite{markus2019}; Li$_2$, N$_2$ and CO are
$2B_0$~\cite{huber1979}. Levels of different nuclear-spin isomers are connected through spectroscopic fits.

\subsubsection*{Reference energies of Table~\ref{tab:energies}}
\emph{Clamped nuclei.}
\begin{itemize}
\item H$_2$ at 1.40~bohr~\cite{pachucki2010bo}; LiH~\cite{tung2011}; H$_3^+$~\cite{pavanello2009eq}; H$_2$O, diffusion Monte Carlo extrapolated to the basis-set limit~\cite{caffarel2016}.
\item Li$_2$: twice the exact atom~\cite{puchalski2008li} minus the measured well depth $8516.709\pm0.004$~cm$^{-1}$~\cite{leroy2009}.
\item Be$_2$: twice the exact atom minus the nonrelativistic well depth $938.6\pm2$~cm$^{-1}$ of~\cite{koput2026}, which agrees with the $934.5\pm2.5$~cm$^{-1}$ of~\cite{lesiuk2019} once its relativistic ($-4.5$~cm$^{-1}$) and QED ($+0.3$~cm$^{-1}$) terms are removed.
\item N$_2$: twice the atom~\cite{chakravorty1993} minus the nonrelativistic clamped-nucleus well depth $955.72\pm0.08$~kJ\,mol$^{-1}$~\cite{thorpe2021}, shifted from 2.0743 to 2.068~bohr ($+0.03$~mHa), with $\pm0.2$~mHa uncertainty from the atom energy.
\item C$_2$: the estimated exact energy $-75.9265\pm0.0008$~Ha of~\cite{bytautas2005}, which corresponds to a well depth of 6.44~eV. A reference built from the more recent measured dissociation energy is 2.4~mHa higher. The measured $D_0 = 602.804\pm0.029$~kJ\,mol$^{-1}$ (50390.5~cm$^{-1}$)~\cite{borsovszky2021}, plus the atomic spin-orbit lowering (59.2~cm$^{-1}$) and the zero-point energy ($924.0\pm0.5$~cm$^{-1}$~\cite{irikura2007}), gives a well depth of 51373.7~cm$^{-1}$. Removing the calculated contributions of scalar relativity ($-0.17$~kcal\,mol$^{-1}$) and of the diagonal Born--Oppenheimer correction ($+0.03$~kcal\,mol$^{-1}$)~\cite{karton2009} gives a nonrelativistic clamped-nucleus well depth of 51422.7~cm$^{-1}$ (6.376~eV), and with the atom energy of~\cite{strasburger2019} a total energy of $-75.92411$~Ha. Against this value our $\Delta$ is $+0.69$~mHa, not $+3.08$~mHa. We keep the published reference in Table~\ref{tab:energies} and Table~\ref{tab:neural}.
\item CH$_4$, NH$_3$ and CO: CCSD(T)/CBS as tabulated in~\cite{pfau2020} (CO at 2.173~bohr). CCSD(T) is not exact, so $\Delta$ for these three molecules is measured from that approximation.
\end{itemize}

\emph{All particles.} Where no direct all-particle calculation exists, we build an \emph{assembled} reference by adding zero-point and diagonal Born--Oppenheimer terms to a clamped-nucleus energy; its uncertainty is that of those component terms. No published all-particle reference exists for N$_2$, CO, H$_2$CO, CH$_4$ or H$_5$O$_2^+$.
\begin{itemize}
\item H$_2$, HD and D$_2$: exact nonrelativistic energies~\cite{pachucki2016h2,pachucki2018hd,pachucki2019d2}, and~\cite{pachucki2018h2} for the $J=1$ level of H$_2$; Be atom~\cite{puchalski2013be}.
\item Li$_2$: twice the finite-mass atom minus $D_0 = 8341.683$~cm$^{-1}$, the measured well depth~\cite{leroy2009} less the zero-point energy $175.026$~cm$^{-1}$~\cite{irikura2007}.
\item Be$_2$: twice the finite-mass atom minus the nonrelativistic $D_0 = 812.0\pm2$~cm$^{-1}$ of~\cite{koput2026}, the same source as the clamped-nucleus reference.
\item H$_3^+$: for the allowed $(1,1)$ level, the non-adiabatic estimate of~\cite{muolo2018}; for the labeled $(0,0)$ level, that value minus the empirical $(0,0)\rightarrow(1,1)$ spacing, $64.12573\pm0.00009$~cm$^{-1}$, fitted to measured levels~\cite{markus2019}.
\item H$_2$D$^+$, D$_2$H$^+$ and D$_3^+$: assembled here from the clamped-nucleus energy~\cite{pavanello2009} plus zero-point energy and mass-scaled diagonal correction (no published totals).
\item H$_2$O: assembled from the clamped-nucleus energy plus zero-point energy~\cite{hewitt2005} and diagonal correction~\cite{valeev2003}.
\item HDO and D$_2$O: the H$_2$O reference plus isotope shifts of $-2.904\pm0.010$ and $-5.888\pm0.020$~mHa, obtained by combining the zero-point energy differences of~\cite{hewitt2005} ($-2.804$ and $-5.688$~mHa) with the change in the diagonal correction when each hydrogen term is scaled by its inverse mass (about $-0.10$ and $-0.20$~mHa).
\end{itemize}

\subsubsection*{Reference bond energies of Table~\ref{tab:bonds}}
\begin{itemize}
\item \emph{Atoms.} Li and Be are exact~\cite{puchalski2008li,puchalski2009li,puchalski2013be}; N and O use the nonrelativistic estimates of~\cite{chakravorty1993} and C that of~\cite{strasburger2019}, each with a normal mass shift.
\item \emph{Experimental $D_0$.} Be$_2$, from the potential of~\cite{meshkov2014} fitted to the spectra of~\cite{merritt2009}; C$_2$~\cite{borsovszky2021}; Li$_2$~\cite{leroy2009}; N$_2$, CO, H$_2$O and H$_2$CO~\cite{atct}.
\item \emph{Relativistic terms.} The experimental values keep their scalar relativistic contributions, which our nonrelativistic calculation omits. Calculated values are $-0.17$~kcal\,mol$^{-1}$ ($-59$~cm$^{-1}$) for C$_2$~\cite{karton2009}; $-0.14$, $-0.16$, $-0.27$ and $-0.34$~kcal\,mol$^{-1}$ ($-49$, $-56$, $-94$ and $-119$~cm$^{-1}$) for N$_2$, CO, H$_2$O and H$_2$CO~\cite{karton2006}; and $-4.5$~cm$^{-1}$ for Be$_2$~\cite{lesiuk2019}. Each lowers the measured bond energy, so removing them would raise the references and increase our deviations by about 0.1 percentage point (0.5 for Be$_2$).
\item \emph{CO.} Two values of $D_0$ disagree: $89614.5\pm3.3$~cm$^{-1}$ from the thermochemical network~\cite{atct}, used here, and $89602.80\pm0.10$~cm$^{-1}$ from a direct spectroscopic measurement~\cite{gong2023}. The difference, 11.7~cm$^{-1}$, is 0.013\% of $D_0$; with the spectroscopic value our $\Delta$ would be $-0.27\%$, not $-0.29\%$.
\end{itemize}

%% file: sections/supplementary_figures.tex
\begin{figure}
	\centering
	\includegraphics{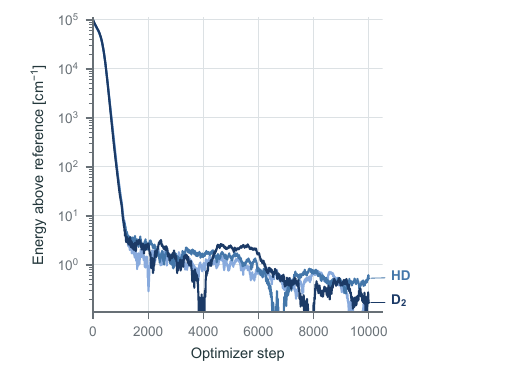}
	\caption{\textbf{Training history of H$_2$, HD and D$_2$.} Energy above reference (cm$^{-1}$, logarithmic) during training, as a centered running mean over 15\% of the step count.}
	\label{fig:conv_H2}
\end{figure}

\begin{figure}
	\centering
	\includegraphics{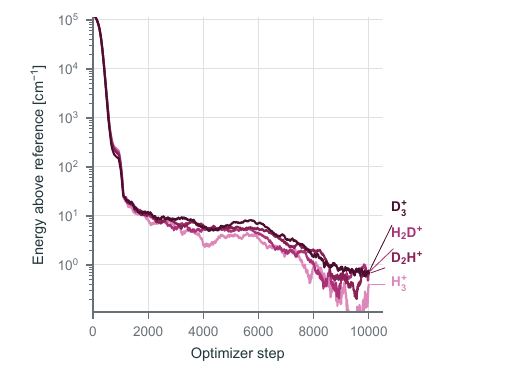}
	\caption{\textbf{Training history of H$_3^+$, H$_2$D$^+$, D$_2$H$^+$ and D$_3^+$.} Energy above reference (cm$^{-1}$, logarithmic) during training, as a centered running mean over 15\% of the step count.}
	\label{fig:conv_H3plus}
\end{figure}

\begin{figure}
	\centering
	\includegraphics{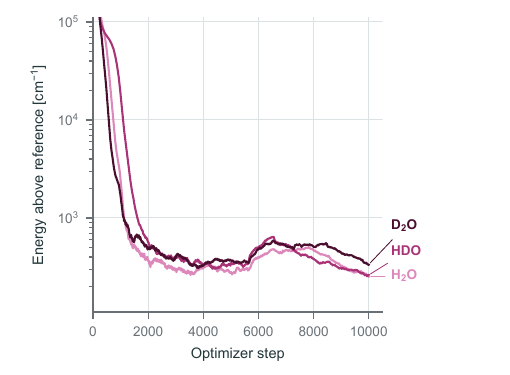}
	\caption{\textbf{Training history of H$_2$O, HDO and D$_2$O.} Energy above reference (cm$^{-1}$, logarithmic) during training, as a centered running mean over 15\% of the step count.}
	\label{fig:conv_H2O}
\end{figure}

\begin{figure}
	\centering
	\includegraphics{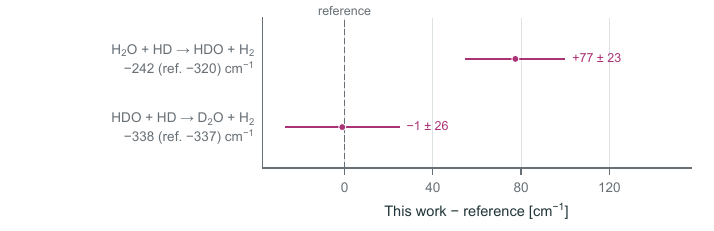}
	\caption{\textbf{Deuteration of water by HD.} Each row gives the reaction energy $\Delta E_0$ from this work and from reference energies (cm$^{-1}$); the plot shows their difference with its 1$\sigma$ statistical uncertainty, and the dashed line marks agreement. Reference shifts of HDO and D$_2$O relative to H$_2$O from zero-point~\cite{hewitt2005} and diagonal-correction differences; their uncertainties are included.}
	\label{fig:reactions_H2O}
\end{figure}

\begin{figure}
	\centering
	\includegraphics{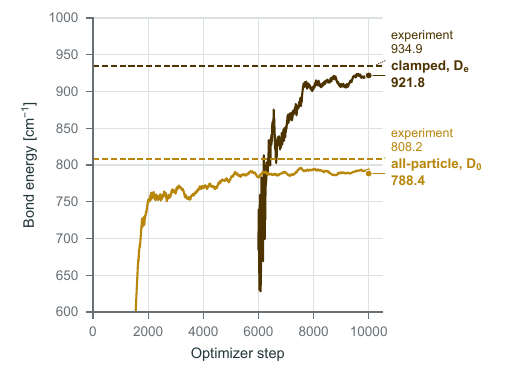}
	\caption{\textbf{The beryllium dimer is bound with clamped nuclei and with all particles quantum.} Bond energy during training, in cm$^{-1}$: exact atoms minus the variational energy of the molecule, so every point is a lower bound. Dark: clamped nuclei ($D_e$); light: all particles ($D_0$). Dashed lines: potential fitted to the measured levels~\cite{merritt2009,meshkov2014} ($D_e = 934.9$, $D_0 = 808.2$~cm$^{-1}$). Dots: frozen evaluations of the final weights. Curves are running means over 15\% of the steps since the start of each archived history. Values below the axis are off scale; the early clamped-nucleus history is not archived.}
	\label{fig:be2}
\end{figure}

%% file: sections/supplementary_tables.tex
\begin{table}
\centering
\caption{\textbf{Cusp coefficients from the single rule of Eq.~\ref{eq:J1}.} $\mu_{ij}$ is the reduced mass and $\ell=1$ for identical fermions of the same spin.}
\label{tab:cusp}
\begin{tabular}{lllll}
\\
\hline
Pair & $\mu_{ij}$ & $q_iq_j$ & $\ell$ & $a_{ij}$ \\
\hline
electron--electron, opposite spin & $\tfrac12$ & $+1$ & 0 & $+\tfrac12$ \\
electron--electron, same spin & $\tfrac12$ & $+1$ & 1 & $+\tfrac14$ \\
electron--nucleus $A$ & $m_A/(m_A+1)$ & $-Z_A$ & 0 & $-Z_A\,m_A/(m_A+1)$ \\
nucleus--nucleus, distinguishable & $m_Am_B/(m_A+m_B)$ & $+Z_AZ_B$ & 0 & $+\mu_{AB}Z_AZ_B$ \\
identical fermionic nuclei, same spin & $m_A/2$ & $+Z_A^2$ & 1 & $+m_AZ_A^2/4$ \\
\hline
\end{tabular}
\end{table}

\begin{table}
\centering
\caption{\textbf{Transformation of the body axes of water.} Bond frame built from the unit vectors $p,q$ from O to
the two protons. The Eckart frame with a symmetric reference has the same parities.}
\label{tab:sectors}
\begin{tabular}{lllll}
\\
\hline
Operation & $p,q$ & $\hat e_a$ & $\hat e_b$ & $\hat e_c$ \\
\hline
Proton exchange $P$ & $p\leftrightarrow q$ & $-\hat e_a$ & $+\hat e_b$ & $-\hat e_c$ \\
Inversion $E^\ast$ & $p\to-p$, $q\to-q$ & $-\hat e_a$ & $-\hat e_b$ & $+\hat e_c$ \\
\hline
\end{tabular}
\end{table}

\begin{table}
\centering
\caption{\textbf{Energies used in the H$_3^+$ deuteration chain.}
All four ions trained identically, so that their common error cancels in the reaction energies of Table~\ref{tab:reactions}. H$_3^+$ is the labeled-proton $(0,0)$ level. $\Delta$ is relative to the references of Table~\ref{tab:energies}, with the 1$\sigma$ statistical uncertainty.}
\label{tab:chain}
\begin{tabular}{lrr}
\\
\hline
Ion & $E$ (Ha) & $\Delta$ (mHa) \\
\hline
H$_3^+$ & $-$1.32343623 & $+0.00194 \pm 0.00072$ \\
H$_2$D$^+$ & $-$1.32527004 & $+0.00396 \pm 0.00070$ \\
D$_2$H$^+$ & $-$1.3272564 & $+0.0036 \pm 0.0012$ \\
D$_3^+$ & $-$1.32938927 & $+0.00473 \pm 0.00079$ \\
\hline
\end{tabular}
\end{table}

\begin{table}
\centering
\small
\small
\setlength{\tabcolsep}{4pt}
\caption{\textbf{Selected results in spectroscopic and astrochemical units.}
Same data as Tables~\ref{tab:energies} and~\ref{tab:reactions}; 1~mHa = 219.475~cm$^{-1}$ = 315.775~K. $D_0$ of H$_2$, HD and D$_2$ from exact finite-mass atoms. Experimental values include relativistic and QED effects that the nonrelativistic calculations omit ($-0.73$~cm$^{-1}$ in $D_0$ of H$_2$~\cite{puchalski2019h2}).}
\label{tab:units}
\begin{tabular}{lrrrr}
\\
\hline
Quantity & This work (cm$^{-1}$) & Reference (cm$^{-1}$) & Experiment (cm$^{-1}$) & This work (K) \\
\hline
$D_0$(H$_2$) & $36118.92 \pm 0.15$ & $36118.80$ & $36118.0697$ & -- \\
$D_0$(HD) & $36406.23 \pm 0.15$ & $36406.51$ & $36405.7825$ & -- \\
$D_0$(D$_2$) & $36748.92 \pm 0.16$ & $36749.09$ & $36748.3623$ & -- \\
H$_3^+$ + HD $\rightarrow$ H$_2$D$^+$ + H$_2$ & $-149.45 \pm 0.31$ & $-149.5$ & -- & $-215.02 \pm 0.44$ \\
H$_2$D$^+$ + HD $\rightarrow$ D$_2$H$^+$ + H$_2$ & $-118.80 \pm 0.37$ & $-118.3$ & -- & $-170.92 \pm 0.54$ \\
D$_2$H$^+$ + HD $\rightarrow$ D$_3^+$ + H$_2$ & $-150.96 \pm 0.38$ & $-150.8$ & -- & $-217.20 \pm 0.55$ \\
$D_e$(Be$_2$), clamped nuclei & $921.8 \pm 3.8$ & -- & $934.9$ & -- \\
$D_0$(Be$_2$), all particles & $788.4 \pm 3.4$ & -- & $808.2$ & -- \\
\hline
\end{tabular}
\end{table}

\begin{table}
\centering
\caption{\textbf{Properties built into the ansatz.} Each property holds by construction for any network weights (the nucleus--nucleus cusp is approximate because of the nuclear well and body frame).}
\label{tab:exact}
\begin{tabular}{p{0.30\textwidth}p{0.30\textwidth}p{0.30\textwidth}}
\\
\hline
Property & How it is imposed & Why it matters \\
\hline
Translation invariance & Coordinates measured from the centroid of all particles & Removes the free center-of-mass motion; the computed energy is the internal energy, with mass polarization included exactly \\
Rotational symmetry ($J=0$; $J=1$ where needed) & Coordinates expressed in a frame attached to three nuclei; for diatomics, inputs that depend only on the distance along and away from the bond & Gives a state of definite angular momentum, as the true ground state has, and removes three dimensions the network would otherwise have to learn are irrelevant \\
Exchange statistics & Pfaffian over each set of identical fermions; distinct labels for nuclei treated as distinguishable & Exact antisymmetry; for nuclei, selects which nuclear-spin level is computed \\
Two-particle cusps & One rule for every pair, $a_{ij}=q_iq_j\mu_{ij}$ (halved for like-spin identical fermions) & Local energy stays finite wherever an electron meets another particle (the nucleus--nucleus cusp is approximate and never sampled), so no clipping is needed \\
Decay and binding & Electron envelope around the nuclei; anharmonic well between nuclei & Normalizable wavefunction for any weights; a sensible starting point for the nuclear motion \\
\hline
\end{tabular}
\end{table}

\begin{table}
\centering
\caption{\textbf{Isotope-exchange reaction energies.}
$\Delta E_0 = E(\text{products}) - E(\text{reactants})$ from all-particle ground-state energies; negative is exothermic. Each chain uses runs of one training length, so their common error cancels. H$_3^+$ is placed in its Pauli-allowed $(1,1)$ level by adding the measured $(0,0)\rightarrow(1,1)$ spacing~\cite{markus2019}. Reference values are computed the same way from the reference energies of Table~\ref{tab:energies}. Uncertainties are 1$\sigma$ statistical.}
\label{tab:reactions}
\begin{tabular}{lrrr}
\\
\hline
Reaction & This work (mHa) & Reference (mHa) & Difference (mHa) \\
\hline
H$_3^+$ + HD $\rightarrow$ H$_2$D$^+$ + H$_2$ & $-0.6809 \pm 0.0014$ & $-0.6811$ & $+0.0002 \pm 0.0014$ \\
H$_2$D$^+$ + HD $\rightarrow$ D$_2$H$^+$ + H$_2$ & $-0.5413 \pm 0.0017$ & $-0.5391$ & $-0.0022 \pm 0.0017$ \\
D$_2$H$^+$ + HD $\rightarrow$ D$_3^+$ + H$_2$ & $-0.6878 \pm 0.0017$ & $-0.6871$ & $-0.0007 \pm 0.0017$ \\
H$_2$O + HD $\rightarrow$ HDO + H$_2$ & $-1.10 \pm 0.10$ & $-1.457 \pm 0.010$ & $+0.35 \pm 0.10$ \\
HDO + HD $\rightarrow$ D$_2$O + H$_2$ & $-1.54 \pm 0.12$ & $-1.537 \pm 0.022$ & $+0.00 \pm 0.12$ \\
\hline
\end{tabular}
\end{table}

\begin{table}
\centering
\caption{\textbf{Energy of nuclear motion.}
$E(\text{all particles}) - E(\text{clamped nuclei})$ against the zero-point energy plus finite-mass shift expected from spectroscopy. Expected values: H$_2$, exact~\cite{pachucki2016h2}; Be$_2$, $D_e - D_0$ (calculated, nonrelativistic~\cite{koput2026}) plus the $^9$Be finite-mass shift; H$_2$O, zero-point energy plus diagonal Born--Oppenheimer correction of the assembled reference; Li$_2$, C$_2$, N$_2$ and CO, experimental zero-point energy~\cite{irikura2007} plus atomic mass shifts (C from~\cite{strasburger2019}; C$_2$ less the 0.05~mHa diagonal correction of~\cite{karton2009}; N$_2$ and CO corrected for their clamped-nucleus bond lengths, 2.068 and 2.173~bohr); CH$_4$, calculated zero-point energy~\cite{owens2016} plus atomic mass shifts; H$_5$O$_2^+$, zero-point energy from MCTDH and diffusion Monte Carlo plus our own Hartree--Fock estimate of the diagonal correction. The H$_5$O$_2^+$ uncertainty allows for the autocorrelation of its samples (Methods).}
\label{tab:nuclear}
\begin{tabular}{lrrr}
\\
\hline
System & This work (mHa) & Expected (mHa) & Difference (mHa) \\
\hline
H$_2$ & $10.4501 \pm 0.0012$ & $10.4507$ & $-0.0006 \pm 0.0012$ \\
Be$_2$ & $2.450 \pm 0.023$ & $2.42$ & $+0.031 \pm 0.023$ \\
H$_2$O & $23.94 \pm 0.14$ & $23.97$ & $-0.03 \pm 0.14$ \\
Li$_2$ & $2.0649 \pm 0.0100$ & $2.01$ & $+0.0504 \pm 0.0100$ \\
C$_2$ & $8.138 \pm 0.064$ & $7.59$ & $+0.552 \pm 0.064$ \\
N$_2$ & $9.47 \pm 0.21$ & $9.61$ & $-0.14 \pm 0.21$ \\
CO & $8.00 \pm 0.19$ & $8.25$ & $-0.24 \pm 0.19$ \\
CH$_4$ & $48.754 \pm 0.079$ & $47.04$ & $+1.717 \pm 0.079$ \\
H$_5$O$_2^+$ & $67.2 \pm 1.0$ & $62.00$ & $+5.2 \pm 1.0$ \\
\hline
\end{tabular}
\end{table}

\begin{table}
\centering
\scriptsize
\setlength{\tabcolsep}{2pt}
\caption{\textbf{Diatomic bond energies (data of Fig.~\ref{fig:d0}).}
$E_\text{atoms}$: sum of finite-mass atom energies; $E$: frozen-evaluation energy of the molecule with all particles quantum and with nuclei clamped at the geometry of the run card (CO corrected to $R_e$ by $-0.97$~mHa). $D_0 = E_\text{atoms} - E$(all particles); $D_e$ is the same with infinite-mass atoms and the clamped-nucleus energy; ZPE $= D_e - D_0$, which also contains the finite-mass shift. Energies in Ha, bond energies in cm$^{-1}$, with 1$\sigma$ statistical uncertainties; \% is $D_0$ as a percentage of experiment. Atoms: H, D exact; $^7$Li~\cite{puchalski2008li,puchalski2009li}; $^9$Be~\cite{puchalski2013be} (exact, so $D_0$ and $D_e$ are lower bounds); N, O nonrelativistic estimates~\cite{chakravorty1993} and C~\cite{strasburger2019}, with the normal mass shift. Experimental $D_0$ includes relativistic and QED effects ($-0.73$~cm$^{-1}$ for the hydrogen series, so the reference ZPE of H$_2$, HD and D$_2$, an exact $D_e$ minus a measured $D_0$, is 0.73~cm$^{-1}$ too large; scalar relativistic terms of $-59$, $-49$ and $-56$~cm$^{-1}$ for C$_2$, N$_2$ and CO~\cite{karton2006,karton2009} and $-4.5$~cm$^{-1}$ for Be$_2$~\cite{lesiuk2019}); the measured $D_e$ of LiH also contains an adiabatic correction of 10.7~cm$^{-1}$~\cite{tung2011}. For C$_2$ and CO it is corrected to spin--orbit-averaged atoms (59 and 108~cm$^{-1}$). $D_e$ is not measured: H$_2$ uses the exact clamped-nucleus value at 1.40~bohr~\cite{pachucki2010bo}; LiH, Li$_2$ and Be$_2$ the $D_e$ of potentials fitted to measured levels (same sources as $D_0$); C$_2$, N$_2$ and CO the experimental $D_0$ plus the experimental zero-point energy~\cite{irikura2007}. The measured $D_e$ of LiD is 5.8~cm$^{-1}$ larger than that of LiH because the adiabatic correction depends on the nuclear mass.}
\label{tab:diatomics}
\begin{tabular}{lrrrrrrrrrr}
\\
\hline
 & & \multicolumn{2}{c}{$E$ (Ha)} & \multicolumn{3}{c}{$D_0$ (cm$^{-1}$)} & \multicolumn{2}{c}{$D_e$ (cm$^{-1}$)} & \multicolumn{2}{c}{ZPE (cm$^{-1}$)} \\
\cline{3-4}\cline{5-7}\cline{8-9}\cline{10-11}
Molecule & $E_\text{atoms}$ (Ha) & all particles & clamped nuclei & This work & Exp. & \% & This work & Ref. & This work & Ref. \\
\hline
H$_2$ & $-$0.9994557 & $-$1.1640256 & $-$1.1744757 & $36118.9 \pm 0.1$ & $36118.1$~\cite{doran2026} & $100.002$ & $38293.0 \pm 0.2$ & $38293.0$ & $2174$ & $2175$ \\
HD & $-$0.9995917 & $-$1.1654706 & as H$_2$ & $36406.2 \pm 0.2$ & $36405.8$~\cite{holsch2023} & $100.001$ & $38293.0 \pm 0.2$ & $38293.0$ & $1887$ & $1887$ \\
D$_2$ & $-$0.9997276 & $-$1.1671680 & as H$_2$ & $36748.9 \pm 0.2$ & $36748.4$~\cite{hussels2022} & $100.002$ & $38293.0 \pm 0.2$ & $38293.0$ & $1544$ & $1545$ \\
LiH & $-$7.9771798 & $-$8.0662132 & $-$8.0705233 & $19540.6 \pm 0.9$ & $19589.8$~\cite{stwalley1993} & $99.75$ & $20293.3 \pm 0.9$ & $20287.7$ & $753$ & $698$ \\
LiD & $-$7.9773157 & $-$8.0671291 & as LiH & $19712 \pm 1$ & $19768.8$~\cite{stwalley1993} & $99.71$ & $20293.3 \pm 0.9$ & $20293.5$ & $582$ & $525$ \\
Li$_2$ & $-$14.9549039 & $-$14.9928122 & $-$14.9948771 & $8320 \pm 1$ & $8341.7$~\cite{leroy2009} & $99.74$ & $8506 \pm 2$ & $8516.7$ & $186$ & $175$ \\
Be$_2$ & $-$29.3328700 & $-$29.3364622 & $-$29.3389122 & $788 \pm 3$ & $808.2$~\cite{meshkov2014} & $97.55$ & $922 \pm 4$ & $934.9$ & $133$ & $127$ \\
C$_2$ & $-$75.6863511 & $-$75.9152831 & $-$75.9234210 & $50245 \pm 9$ & $50449.7$~\cite{borsovszky2021} & $99.59$ & $51271 \pm 10$ & $51373.7$ & $1026$ & $924$ \\
N$_2$ & $-$109.1741219 & $-$109.5314177 & $-$109.5408858 & $78417 \pm 19$ & $78687.0$~\cite{atct} & $99.66$ & $79556 \pm 43$ & $79862.8$ & $1139$ & $1176$ \\
CO & $-$112.9079003 & $-$113.3155276 & $-$113.3245012 & $89464 \pm 19$ & $89721.6$~\cite{atct} & $99.71$ & $90488 \pm 38$ & $90803.4$ & $1024$ & $1082$ \\
\hline
\end{tabular}
\end{table}

\begin{table}
\centering
\scriptsize
\renewcommand{\arraystretch}{0.72}
\caption{\textbf{Clamped-nucleus energies compared with earlier neural-network wavefunctions.}
All differences are from the clamped-nucleus references of Table~\ref{tab:energies}. Pretraining: whether the network is first fitted to Hartree--Fock orbitals; this work starts from random weights. Training steps are not directly comparable between methods: a step of this work uses 16{,}000 walkers and a natural-gradient update. Digits in parentheses are the 1$\sigma$ statistical uncertainty of each energy. $^\S$A reference built from the measured dissociation energy is 2.4~mHa higher (Supplementary Text).}
\label{tab:neural}
\begin{tabular}{lrrrrc}
\\
\hline
Method & $E$ (Ha) & $E-E_\text{ref}$ (mHa) & Parameters & Training steps & Pretraining \\
\hline
\multicolumn{6}{l}{\textbf{H$_2$O} ($E_\text{ref} = -76.43894$~Ha)} \\
This work & $-76.43777(12)$ & $+1.17$ & $0.20$~M & 6{,}000 & no \\
FermiNet (NES)~\cite{pfau2024} & $-76.43779(4)$ & $+1.15$ & -- & 200{,}000 & yes \\
Psiformer (NES)~\cite{pfau2024} & $-76.43809(2)$ & $+0.85$ & -- & 200{,}000 & yes \\
\hline
\multicolumn{6}{l}{\textbf{NH$_3$} ($E_\text{ref} = -56.56440$~Ha)} \\
This work & $-56.563359(78)$ & $+1.041$ & $0.29$~M & 6{,}000 & no \\
FermiNet (2020)~\cite{pfau2020} & $-56.56295(8)$ & $+1.45$ & $0.70$~M & 200{,}000 & yes \\
FermiNet small (2023)~\cite{vonglehn2023} & $-56.56347(4)$ & $+0.93$ & $0.74$~M & 200{,}000 & yes \\
FermiNet large (2023)~\cite{vonglehn2023} & $-56.56387(3)$ & $+0.53$ & $2.82$~M & 200{,}000 & yes \\
Psiformer (large)~\cite{vonglehn2023} & $-56.56381(2)$ & $+0.59$ & $6.47$~M & 200{,}000 & yes \\
LapNet~\cite{li2024lapnet} & $-56.56359(2)$ & $+0.81$ & $1.93$~M & 200{,}000 & yes \\
NucleoNet~\cite{gao2026nucleonet} & $-56.56389(1)$ & $+0.51$ & $0.11$~M & 150{,}000 & yes \\
\hline
\multicolumn{6}{l}{\textbf{CH$_4$} ($E_\text{ref} = -40.51500$~Ha)} \\
This work & $-40.514409(54)$ & $+0.591$ & $0.30$~M & 6{,}000 & no \\
FermiNet (2020)~\cite{pfau2020} & $-40.51400(7)$ & $+1.00$ & $0.71$~M & 200{,}000 & yes \\
FermiNet small (2023)~\cite{vonglehn2023} & $-40.51430(3)$ & $+0.70$ & $0.74$~M & 200{,}000 & yes \\
Psiformer (large)~\cite{vonglehn2023} & $-40.51461(1)$ & $+0.39$ & $6.47$~M & 200{,}000 & yes \\
LapNet~\cite{li2024lapnet} & $-40.51445(2)$ & $+0.55$ & $1.93$~M & 200{,}000 & yes \\
NucleoNet~\cite{gao2026nucleonet} & $-40.51471(1)$ & $+0.29$ & $0.11$~M & 150{,}000 & yes \\
\hline
\multicolumn{6}{l}{\textbf{N$_2$} ($E_\text{ref} = -109.54239$~Ha)} \\
This work & $-109.54089(19)$ & $+1.50$ & $0.19$~M & 10{,}000 & no \\
FermiNet (2020)~\cite{pfau2020} & $-109.5388(1)$ & $+3.59$ & $0.71$~M & 200{,}000 & yes \\
FermiNet small (2023)~\cite{vonglehn2023} & $-109.54046(6)$ & $+1.93$ & $0.77$~M & 200{,}000 & yes \\
FermiNet large (2023)~\cite{vonglehn2023} & $-109.54148(6)$ & $+0.91$ & $2.94$~M & 200{,}000 & yes \\
Psiformer (large)~\cite{vonglehn2023} & $-109.54179(4)$ & $+0.60$ & $6.53$~M & 200{,}000 & yes \\
LapNet~\cite{li2024lapnet} & $-109.54128(4)$ & $+1.11$ & $1.96$~M & 200{,}000 & yes \\
NucleoNet~\cite{gao2026nucleonet} & $-109.54195(3)$ & $+0.44$ & $0.12$~M & 150{,}000 & yes \\
\hline
\multicolumn{6}{l}{\textbf{CO} ($E_\text{ref} = -113.32550$~Ha)} \\
This work & $-113.32353(17)$ & $+1.97$ & $0.19$~M & 10{,}000 & no \\
FermiNet (2020)~\cite{pfau2020} & $-113.3218(1)$ & $+3.70$ & $0.71$~M & 200{,}000 & yes \\
FermiNet small (2023)~\cite{vonglehn2023} & $-113.32354(7)$ & $+1.96$ & $0.77$~M & 200{,}000 & yes \\
Psiformer (large)~\cite{vonglehn2023} & $-113.32466(3)$ & $+0.84$ & $6.53$~M & 200{,}000 & yes \\
LapNet~\cite{li2024lapnet} & $-113.32417(4)$ & $+1.33$ & $1.96$~M & 200{,}000 & yes \\
NucleoNet~\cite{gao2026nucleonet} & $-113.32465(3)$ & $+0.85$ & $0.12$~M & 150{,}000 & yes \\
\hline
\multicolumn{6}{l}{\textbf{C$_2$}$^\S$ ($E_\text{ref} = -75.92650$~Ha)} \\
This work & $-75.923421(47)$ & $+3.079$ & $0.19$~M & 14{,}000 & no \\
Psiformer (NES)~\cite{pfau2024} & $-75.92258(2)$ & $+3.92$ & -- & 100{,}000 & yes \\
\hline
\multicolumn{6}{l}{\textbf{LiH} ($E_\text{ref} = -8.0705473$~Ha)} \\
This work & $-8.0705233(43)$ & $+0.024$ & $0.19$~M & 6{,}000 & no \\
FermiNet (2020)~\cite{pfau2020} & $-8.07050(1)$ & $+0.05$ & $0.67$~M & 200{,}000 & yes \\
Psiformer (large)~\cite{vonglehn2023} & $-8.070536(4)$ & $+0.011$ & $6.37$~M & 200{,}000 & yes \\
LapNet~\cite{li2024lapnet} & $-8.070523(4)$ & $+0.024$ & $1.88$~M & 200{,}000 & yes \\
NucleoNet~\cite{gao2026nucleonet} & $-8.070544(2)$ & $+0.003$ & $0.10$~M & 150{,}000 & yes \\
\hline
\multicolumn{6}{l}{\textbf{Be$_2$} ($E_\text{ref} = -29.33899$~Ha)} \\
This work & $-29.338912(17)$ & $+0.077$ & $0.19$~M & 10{,}000 & no \\
\hline
\multicolumn{6}{l}{\textbf{Li$_2$} ($E_\text{ref} = -14.9949260$~Ha)} \\
This work & $-14.9948771(78)$ & $+0.049$ & $0.19$~M & 10{,}000 & no \\
FermiNet (2020)~\cite{pfau2020} & $-14.99475(1)$ & $+0.18$ & $0.68$~M & 200{,}000 & yes \\
Psiformer (small)~\cite{vonglehn2023} & $-14.99486(1)$ & $+0.07$ & $1.60$~M & 200{,}000 & yes \\
LapNet~\cite{li2024lapnet} & $-14.99485(1)$ & $+0.08$ & $1.89$~M & 200{,}000 & yes \\
NucleoNet~\cite{gao2026nucleonet} & $-14.994913(4)$ & $+0.013$ & $0.10$~M & 150{,}000 & yes \\
\hline
\end{tabular}
\end{table}